%% file: main.tex
\documentclass{article}

\usepackage[margin=2.5cm]{geometry}
\usepackage{enumitem}
\usepackage{amsmath,amssymb}
\usepackage{setspace}
\usepackage{graphicx}
\usepackage{longtable}
\usepackage{array}
\usepackage{booktabs}
\usepackage{tabularx}
\usepackage{placeins}
\usepackage{amsfonts}
\usepackage{subcaption}
\usepackage{xcolor}
\usepackage{authblk}
\usepackage[normalem]{ulem}
\usepackage{titletoc}
\usepackage[numbers,sort&compress]{natbib}

\usepackage[hidelinks]{hyperref}

\setlist{nosep}
\begin{document}

\title{Endogenous amplification on TikTok during a crisis event}

\author{Eva Rifà$^{1,2}$, Julian Vicens$^{1}$, Emanuele Cozzo$^{3,4,5,6}$}
\date{%
    $^1$Eurecat, Centre Tecnològic de Catalunya, Barcelona, Spain\\%
    $^2$Facultat de Física, Universitat de Barcelona (UB), Barcelona, Spain\\%
    $^3$Universitat de Barcelona Institute of Complex Systems (UBICS), Universitat de Barcelona, Barcelona, Spain\\%
    $^4$Departament de Física de la Matèria Condensada, Universitat de Barcelona, Barcelona, Spain\\%
    $^5$CNSC, Universitat Oberta de Catalunya, Barcelona, Spain\\
    $^6$Heurística Lab, Barcelona, Spain\\[2ex]%
    \today
}

\maketitle

\input{sections/abstract}


\input{sections/introduction}

\input{sections/methods}

\input{sections/results}
\input{sections/discussion}

\input{sections/declarations}

\input{sections/supplementary}

\FloatBarrier
\bibliographystyle{unsrtnat} 
\bibliography{bibliography}

\end{document}

%% file: sections/abstract.tex
\begin{abstract}

Crisis episodes produce sudden bursts of activity on social media followed by persistent attention. Whether these patterns can be explained by external events alone or also involve endogenous amplification remains an open question. This distinction is particularly challenging on TikTok, where relationships between videos are not directly observable and content visibility is strongly shaped by algorithmic recommendation. We investigate exogenous and endogenous contributions to TikTok video publication dynamics during the October 2024 DANA floods in Valencia. We analyze three distinct narratives: general flood-related activity (DANA), misinformation surrounding the Bonaire parking garage (Bonaire), and protests calling for the resignation of the regional president (Mazón). Using a Bayesian Hawkes framework, we compare models with and without self-excitation to assess whether endogenous temporal dependencies improve the explanation of observed publication patterns. Predictive model comparison favors the inclusion of self-excitation across all three narratives. The inferred Hawkes decay times were approximately 0.52 hours for DANA, 1.22 hours for Bonaire and 1.17 hours for Mazón, with corresponding branching ratios of 0.82, 0.66 and 0.69. These estimates indicate subcritical self-exciting dynamics, with differences in the strength and timescale of amplification across narratives. We also identify recurring visual content in the Bonaire narrative, whereas DANA exhibits greater visual heterogeneity. Overall, our findings suggest that external events alone do not fully account for the observed temporal patterns of TikTok video publication. Our simulation-validated framework provides a way to quantify and compare exogenous and endogenous contributions to online activity during crises.

\end{abstract}

%% file: sections/introduction.tex
\section{Introduction}
{
Social media platforms operate within an attention economy in which personalized recommendation systems influence the visibility and circulation of content~\cite{JRC144603}. During crises and disasters, external events can trigger abrupt increases in public attention as people seek information, share updates, and coordinate responses~\cite{Castillo_2016, Muniz-Rodriguez_Ofori_Bayliss_Schwind_Diallo_Liu_Yin_Chowell_Fung_2020, ReuterChristian2022AEPo}. However, public attention may persist beyond the initial triggering event, potentially reflecting both continued external attention and amplification associated with previous activity. This raises a central question: to what extent can the temporal dynamics of crisis-related activity be explained by external drivers alone, and to what extent does accounting for short-term dependence improve their description?

These dynamics are particularly interesting to examine on TikTok, one of the largest online platforms in Europe~\cite{tiktok_eu_recipients}. Unlike earlier social networking platforms, TikTok prioritizes user-content interactions through algorithmically curated recommendations rather than interpersonal connections~\cite{ibrahim_systematic_2026}. Similar feed-centric dynamics have been adopted by other platforms, including YouTube, Instagram and X. On such platforms, activity bursts may reflect responses to external events, interaction between users, or exposure mediated by recommendation systems.

}

{
The distinction between external drivers and endogenous amplification has a long history in the study of collective dynamics~\cite{Sornette2006}. In a self-exciting process, each event temporarily increases the expected rate of subsequent events, producing a dependence on past activity that gradually decays over time. Hawkes processes provide a statistical framework for combining such self-excitation with external drivers~\cite{koyama_statistical_2020, laub_hawkes_2025}. Originally developed and applied across fields such as seismology, finance, and epidemiology~\cite{saichev_generation-by-generation_2010, wheatley_endoexo_2019, lei_endo-exo_2025}, self-exciting models have also been used to characterize collective attention and information diffusion online. Applications include attention bursts~\cite{10.1073/pnas.0803685105}, retweet cascades and content popularity~\cite{zhao_seismic_2015, kobayashi_tideh_2016}, and hashtag activity~\cite{PhysRevE.98.052304}.

}

{
Many applications of self-exciting models to social media involve observable interactions, such as reposts or replies, that can be associated with information diffusion. TikTok publication data generally lack equivalent observable parent-offspring relationships between videos. Moreover, content exposure is only partially observable and is strongly mediated by personalized recommendations. Recent experimental work suggests that TikTok recommendations can rapidly reinforce content aligned with user interests~\cite{baumann_dynamics_2026}.

Consequently, self-excitation inferred from publication timestamps cannot be directly attributed to interpersonal contagion or algorithmic amplification. This motivates examining whether self-exciting models improve the predictive description of TikTok publication activity beyond specified external drivers, and how the inferred temporal dependence varies across narratives arising from the same crisis. A complementary question is whether this dependence is accompanied by the recurrence of visually similar content.

}
{
We investigate these questions using TikTok activity associated with the October 2024 DANA floods in Valencia, Spain (hereafter referred to as the DANA event). The disaster generated intense online activity involving emergency communication, mutual-aid coordination, political mobilization, and misinformation~\cite{LópezCarrión_Llorca-Abad_2025,Calvo2025BulosBarro}. Previous studies have examined the challenges of distinguishing information, opinion and misinformation in DANA-related TikTok videos~\cite{LARAGONZÁLEZ_QUILES_2026}, as well as the emotional and high-engagement characteristics of misleading content~\cite{arcos2025divergentemotionalpatternsdisinformation, FerruzGonzalez2026DANA}.

Rather than treating crisis activity as a homogeneous phenomenon, we compare three different narratives arising from the same broader event: general flood-related activity (DANA dataset), the false narrative concerning the Bonaire parking (Bonaire dataset), and the protests calling for the resignation of the Valencian regional president (Mazón dataset). This allows us to examine how temporal publication dynamics differ across narratives associated with the same crisis.

We model video publication activity using a Bayesian Hawkes framework. The exogenous component represents baseline activity, seasonality, and responses to documented external events, while the self-exciting component captures short-term temporal dependence. We compare nested models using predictive criteria to assess whether accounting for previous publication activity improves model performance, and estimate the strength and duration of this dependence. Because inference is performed on aggregated video counts, we validate the continuous-to-discrete procedure using simulated continuous-time event sequences. Finally, we examine the temporal recurrence of visually similar video frames to assess whether short-timescale temporal dependence is accompanied by rapid reuse of visual material.

}

{
The study addresses three research questions: (RQ1) Does including self-excitation improve the predictive description of each crisis-related narrative beyond the modeled external drivers? (RQ2) How do the effective strength and characteristic timescale of temporal amplification vary across narratives? (RQ3) Is short-timescale temporal amplification accompanied by the rapid recurrence of visually similar content, and how does this relationship differ between general activity and misinformation?

This work makes three contributions. First, it applies a Bayesian Hawkes framework to distinguish external drivers from self-exciting temporal dependence in TikTok publication activity. Second, it evaluates the inference procedure using continuous-time simulations to characterize parameter recovery and the limitations introduced by temporal aggregation. Third, it combines temporal inference with visual recurrence analysis to examine how similar temporal amplification signatures can coexist with different patterns of content reuse.

}

{
The remainder of the article is organized as follows. Section~\ref{sec_methods} describes the datasets and methods. Section~\ref{sec_results} presents the empirical and validation results. Section~\ref{sec_discussion} discusses their interpretation, limitations, and implications.

}

%% file: sections/methods.tex
\section{Methods}
\label{sec_methods}
\subsection{Data}


We collected metadata from publicly available TikTok videos related to the 2024 DANA floods in Valencia, Spain. The data were retrieved using the TikTok Research API~\cite{noauthor_research_nodate}, which provides access to video metadata within specified date ranges, subject to daily request limits.

We analyzed three datasets representing distinct narratives. The first dataset captures the broader response to the DANA event, and it was constructed using queries containing the keyword ``DANA" and contained 131,180 videos. The second dataset focused on misinformation surrounding the underground parking garage of the Bonaire shopping center. It was constructed using queries containing ``Bonaire" and comprised 2,740 videos. The third dataset focused on recurring protests demanding political accountability for the DANA response. It was constructed using variants of ``Mazón Dimisión'' (Mazón resignation in English) and contained 13,431 videos. 

The datasets are summarized in Table~\ref{dataset_summary} in the Appendix. The DANA and Bonaire queries were restricted to accounts registered in Spain, to reduce the inclusion of videos unrelated to the event. We identified an apparent reduction in data availability on 26 November 2024 and conducted additional retrieval checks to characterize this issue, as detailed in Appendix~\ref{data_gap_section}.

\subsubsection*{DANA floods of 2024}
On 29 October 2024, an exceptional episode of torrential and persistent rainfall associated with a cut-off low caused severe flash flooding in eastern and southeastern Spain, with the greatest impacts occurring in the province of Valencia~\cite{meteorologia_estudio_nodate, Pérez-Zanón_2026}. The floods caused more than 200 deaths and extensive damage to homes, infrastructure, businesses, and agricultural land~\cite{MAPA_DANA_2025}. 

The general DANA dataset is the largest that we study, representing the broad crisis conversation rather than a single narrative. Through a topic analysis with the video descriptions we identified a high diversity of themes. The largest topic contained 22,927 texts and focused on representations of the floods and immediate consequences of the disaster, including damage, rescue and solidarity activities and real-time updates. Other important topics included coverage of extreme weather, political controversy, mutual aid, and news reporting. The complete topic descriptions are provided in the Appendix~\ref{section_topic_analysis}.

\subsubsection*{The Bonaire misinformation narrative}
The DANA crisis was accompanied by multiple false and misleading claims on social media, including dam demolitions or clothing donations~\cite{Calvo2025BulosBarro}. One of the most notorious false narratives claimed that hundreds of bodies were present in the flooded underground parking garage of the Bonaire shopping center, located in Aldaia, Valencia. Subsequent inspection by the Spanish National Police found no victims at that location~\cite{noauthor_parking_2024}. The claim was amplified by high-visibility media and social media accounts~\cite{artuch2025bonaire}. Among the widely circulated messages was a post stating that there were ``many bodies" in the parking garage~\cite{elplural2024bonaire}.

Topic analysis of the video descriptions identified themes related to rumors and collective alarm, opportunistic exploitation of the event, conflict over the authority to provide information and verification.

\subsubsection*{Mazón resignation protests}

The third dataset includes videos related to recurring mobilizations concerning political responsibility for the management of the DANA and calling for the resignation of the then president of the Valencian regional government~\cite{galvezhernandez2025dana, jones_mazon_2025}. We refer to this dataset as the Mazón resignation protest narrative.

The analyzed period extended from the aftermath of the disaster to 10 November 2025 and included the recurring sequence of general mobilizations held between the first major demonstration on 9 November 2024 and the resignation of Mazón on 3 November 2025 (see Appendix~\ref{appendix_protests}, Table~\ref{protests_dates} for the dates of the demonstrations).

Topic analysis of the video descriptions identified themes concerning political responsibility, sustained mobilization, demands for justice, collective memory, and the extension of the controversy into broader political debates.

\subsection{Exploratory burstiness analysis}
To characterize temporal fluctuations in publication activity, we computed the Fano factor across time windows of width $\Delta$, defined as
\begin{equation}
    F(\Delta)= \frac{\operatorname{Var}[N(\Delta)]} {\mathbb{E}[N(\Delta)]}
\end{equation}

where $N(\Delta)$ denotes the number of publications within a time window of width $\Delta$. For a homogeneous Poisson process, $F(\Delta)=1$, while values greater than one indicate overdispersion and temporal clustering. 

\subsection{Bayesian framework}
To characterize exogenous and self-exciting contributions to TikTok publication activity, we adopted a Bayesian framework for model comparison and parameter estimation~\cite{gelman_bayesian_2020}.

For a given model $M$, Bayes' theorem describes the relation between the conditional probabilities of model parameters $\theta$ and the data $d$~\cite{10.1093/rasti/rzad051}:
\begin{equation}
    p(\theta \mid d, M) = \frac{p(d \mid \theta, M)p(\theta \mid M)}{p(d \mid M)}
\end{equation}

where $p(\theta \mid d, M) $ is the posterior distribution of the parameters, given the observed data $d$ and the model $M$, $p(d \mid \theta, M)$ is the likelihood, $p(\theta \mid M)$ is the prior distribution and $p(d \mid M)$ is the model evidence.

We first introduce the model specifications and their corresponding prior distributions, followed by the inference procedure, convergence diagnostics, and predictive model comparison.

\subsubsection{Model}

We compare three nested models of increasing complexity: M0 (baseline) includes baseline intensity and seasonal variability, M1 (exogenous) extends M0 by incorporating external shocks with exponential decay, and M2 (self-exciting) extends M1 by incorporating a Hawkes self-exciting component. We first describe the full model M2, from which M0 and M1 are obtained by removing the corresponding components.

Video publication timestamps were binned into non-overlapping intervals of width $\Delta t$, producing a count series $y_t$ for $t = 1, ..., M$. Time was expressed in days throughout the model, with a bin width of $\Delta t=5/1440$ days (five minutes). We model $y_t$ as observations of a point process with conditional intensity decomposed into exogenous and endogenous components:

\begin{equation}
    \lambda(t) = \lambda_{\text{exo}}(t) + \lambda_{\text{endo}}(t).
\end{equation}

We define the endogenous and exogenous intensity fractions
\begin{equation}
    f_{\text{endo}}(t) = \frac{\lambda_{\text{endo}}(t)}{\lambda_{\text{endo}}(t)+\lambda_{\text{exo}}(t)}, \quad
    f_{\text{exo}}(t) = \frac{\lambda_{\text{exo}}(t)}{\lambda_{\text{endo}}(t)+\lambda_{\text{exo}}(t)}.
\end{equation}

The exogenous component $\lambda_{\text{exo}}(t)$, includes both seasonality and explicit external shocks that represent known external events:

\begin{equation}
    \log \lambda_{exo}(t) = \beta_0 + f_{\text{season}}(t) + f_{\text{shock}}(t).
\end{equation}

Here, $\beta_0$ represents the baseline log-intensity that we infer. Seasonal variation $f_{\text{season}}(t)$ was represented as the sum of daily and weekly Fourier components

\begin{equation}
    f_{\text{season}}(t) = f_{\text{daily}}(t) + f_{\text{weekly}}(t)
\end{equation}
where each periodic component is defined as
\begin{equation}
    f_P(t)
    =
    \sum_{j=1}^{H_P}
    \left[
        a_{P,j}\cos\left(\frac{2\pi jt}{P}\right)
        +
        b_{P,j}\sin\left(\frac{2\pi jt}{P}\right)
    \right].
\end{equation}
where $P$ is the period, $j$ the harmonic number and $a_{P,j}$ and $b_{P,j}$ are Fourier coefficients that are inferred. $H_P$ are the number of harmonics used for daily and weekly periodicity respectively ($H_d$ = 12 and $H_w$ = 3). The external shock is modeled with an exponentially decaying function with a smooth onset:
\begin{equation}
    f_{\text{shock}}(t)=\sum_{k} \alpha_k h_k(t)
\end{equation}
with
\begin{equation}
    h_k(t)
    =
    \frac{1}{
        1+\exp[-(t-s_k)/c]
    }
    \exp\left[
        -\frac{\max(t-s_k,0)}{\tau_k}
    \right].
\end{equation}
The sigmoid provides a smooth approximation to shock activation. The transition scale was set to \(c=2\Delta t\).
We infer the exact shock onset times, the amplitudes $\alpha_k$ and decay constants $\tau_k$. The endogenous component $\lambda_{\text{endo}}(t)$ of the intensity is modeled as a self-exciting Hawkes process with exponential kernel:

\begin{equation}
\lambda_{\text{endo}}(t) = \sum_{t_i<t} \alpha_H e^{-\beta_H (t-t_i)} .
\end{equation}
$\alpha_H$ is the instantaneous increase in intensity triggered by a single past event. $\beta_H$ is the exponential decay rate, while $\tau_H=1/\beta_H$ defines the characteristic relaxation timescale. 
The branching ratio:
\begin{equation}
\label{n_cont}
    n = \int_0^\infty \alpha_H e^{-\beta_H t}\,dt = \frac{\alpha_H}{\beta_H}
\end{equation}
is the expected number of offspring events triggered by each event through self-excitation. For $n<1$ the process is subcritical, whereas $n\to 1$ corresponds to increasingly persistent endogenous dynamics. Although the continuous-time Hawkes likelihood

\begin{equation}
    \log p(\{t_i\}|\lambda)=\sum_{i=1}^N\log\lambda(t_i) - \int_0^T\lambda(t)dt
\end{equation}

is tractable for an exponential kernel, we adopt a discrete-time approximation based on aggregated publication counts. This allows a common temporal representation for predictive model comparison. The approximation removes the temporal ordering of the events within bins and improves as the bin width becomes small relative to the Hawkes decay timescale. We therefore evaluate its accuracy through continuous-time simulations fitted with the discrete-time framework, as described in Section~\ref{sec_validation}.

The discrete-time exogenous component becomes $\lambda_{exo,t}=\text{exp}(\eta_t)$ at each bin, where $\eta_t = \beta_0 + f_{\text{season}}(t) + f_{\text{shock}}(t)$, and the endogenous term is computed by:
\begin{equation}
    h_t = \phi h_{t-1}+\alpha_H y_{t-1}, 
\end{equation}
with 
\begin{equation}
     \phi=e^{-\beta_H \Delta t}
\end{equation}
so that the total intensity in each bin is $\lambda_t = \lambda_{exo, t} + h_t$. The discrete-time model approximates the continuous-time conditional intensity by evaluating it on a regular temporal grid. Counts within each bin are modeled using a Poisson distribution whose mean is the bin width multiplied by the corresponding discrete intensity.

\begin{equation}
y_t \sim \mathrm{Poisson}(\lambda_t \Delta t).
\end{equation}

The corresponding discrete-time log-likelihood is

\begin{equation}
\log p(\mathbf y \mid \lambda)
=
\sum_{t=1}^{M}
\left[
y_t \log(\lambda_t\Delta t)
-
\lambda_t\Delta t
-
\log(y_t!)
\right].
\end{equation}

The effective branching ratio of the discrete-time approximation is defined as:
\begin{equation}
\label{neff}
    n_{\text{eff}} = \frac{\alpha_H\Delta t}{1-\phi} = n  \frac{\beta_H\Delta t}{1-\phi}
\end{equation}
which approaches the continuous-time branching ratio $n \approx \frac{\alpha_H}{\beta_H}$ in the limit $\beta_H\Delta t\to 0$. When we are not in the continuous time limit, $n_{\text{eff}}$ is always greater than $n$ (see Appendix~\ref{sec_sensitivity}). From the endogenous component we infer $n_{\text{eff}}$ and $\beta_H$, while $\alpha_H$ is derived deterministically from Eq.~\ref{neff}.

Time bins affected by the issue of reduced data availability were excluded from the likelihood while preserving the original temporal grid. 

\subsubsection{Priors}
We assigned weakly informative priors to the model parameters. The baseline log-intensity $\beta_0$ was assigned a Gaussian prior centered at the logarithm of the empirical mean publication rate and a unit standard deviation to allow substantial deviations from the empirical value:
\begin{equation}
    \beta_0 \sim \mathcal{N}(\mu_{\text{emp}}, 1^2), \quad \mu_{\text{emp}}
=
\log
\left(
\frac{\bar y}{\Delta t}
\right).
\end{equation}
The empirical prior centers were approximately $\mu_{\text{emp}}^{\text{DANA}} = $ 6.90, $\mu_{\text{emp}}^{\text{Bonaire}} = $ 2.93 and $\mu_{\text{emp}}^{\text{Mazón}} = $ 3.55, corresponding to publication rates of approximately 995.6, 18.8, and 34.9 videos per day, respectively.

Daily and weekly seasonal components are modeled using Fourier bases. The corresponding coefficient vectors $\beta_{\text{daily}} \in \mathbb{R}^{2H_d}$ and $\beta_{\text{weekly}} \in \mathbb{R}^{2H_w}$ are assigned zero-centered Gaussian priors with a standard deviation of 0.5:
\begin{equation}
    \beta_{\text{daily}} \sim \mathcal{N}(0, 0.5^2I), \ \beta_{\text{weekly}} \sim \mathcal{N}(0, 0.5^2I)
\end{equation}

Shock onset times ($s_k$) were assigned informative Gaussian priors, centered on documented event times, with a standard deviation of 0.2 days (4.8 hours). This allowed some uncertainty regarding the exact timing of the external event's impact, while restricting large deviations. 

\begin{equation}
    s_k \sim \mathcal{N}(s_k^{\text{known}},0.2^2)
\end{equation}

It was found that broader priors for the onset times resulted in weak identification between shock onset time, magnitude and decay duration. This issue was particularly aggravated in the Mazón protest case, where multiple external shocks were included. Consequently, the documented demonstration times were fixed in the Mazón case, whereas shock onsets were inferred for DANA and Bonaire.

Shock amplitudes $\alpha_k$ were assigned half-normal priors with standard deviation of 2, constraining them to be positive and allowing substantial increase in publication intensity.

\begin{equation}
    \alpha_k \sim \text{HalfNormal}(2).
\end{equation}

Shock decay timescales $\tau_k$ were modeled with a log-normal prior with a median of three days and a log scale standard deviation of 0.5. The three day reference value was chosen to represent a response to external events lasting several days, while allowing multiplicative variation around this timescale. 
\begin{equation}
    \tau_k \sim \text{LogNormal}(\log 3, 0.5^2).
\end{equation}

Regarding the Hawkes self-excitation component, the effective branching ratio was assigned a log-normal prior with median 0.6 and log-scale standard deviation 0.6. This prior favors moderate amplification while retaining uncertainty, including support for values above the critical threshold:
\begin{equation}
    n_{\text{eff}} \sim \text{LogNormal}(\log 0.6, 0.6^2).
\end{equation}
The Hawkes decay rate $\beta_H$ was assigned a log-normal prior corresponding to a reference decay timescale of 0.5 days (12 hours), with a log-scale standard deviation of 0.5:
\begin{equation}
    \beta_H \sim \text{LogNormal}(\log(2), 0.5^2).
\end{equation}
This reference timescale allowed for persistent temporal dependence over several hours without fixing the decay rate to a short timescale. A summary of all the priors is provided in Table~\ref{priors_summary} in the Appendix.

\subsubsection{Inference and diagnostics}
For inference and diagnostics we used the library PyMC~\cite{pymc2023} (version 6.3.1) implemented in Python that supports the full Bayesian workflow. Posterior distributions were inferred with the NUTS algorithm (No-U-Turn Sampler)~\cite{hoffman2011nouturnsampleradaptivelysetting}, which uses gradients of the log-posterior to generate samples from the posterior distribution. Posterior expectations were then approximated through Monte Carlo integration over those samples. The recursive Hawkes computation was implemented via PyTensor's scan primitive. For each dataset and model, we ran four chains of 1500 tuning iterations followed by 1200 samples per chain (4800 total posterior draws), with the target acceptance probability 0.95 for all models. Convergence was monitored via the Gelman-Rubin statistic ($\hat{R}$)
and effective sample size (ESS). 
Complete convergence diagnostics are provided in Appendix~\ref{model_comparison_section}. 
A bin width of five minutes was adopted to limit temporal aggregation effects while maintaining computational tractability. Preliminary sensitivity analyses indicated that estimates of self-excitation strength were sensitive to coarser temporal aggregation (Appendix~\ref{sec_sensitivity}).
Model comparison was performed using Pareto-smoothed importance-sampling leave-one-out cross-validation (PSIS-LOO)~\cite{Vehtari2017}. For each candidate model, PSIS-LOO was applied to the pointwise conditional log-likelihood contributions of the binned count series. Because the self-exciting intensity depends on previous observations, this provides an approximate assessment of conditional predictive performance under the observed temporal history, rather than a direct evaluation of forecasting performance on unseen future periods. Models were compared using their expected log predictive density (ELPD), with larger values indicating better performance under this criterion.




\FloatBarrier

\subsubsection{Validation}
\label{sec_validation}

A higher value of predictive performance does not necessarily imply correct identification of the underlying mechanism. To assess whether our Bayesian framework could distinguish exogenous from self-exciting dynamics, we performed simulation-based validation of model selection and parameter recovery.

We generated continuous-time event sequences under known exogenous (M1) and self-exciting (M2) models, considering several parameter configurations. Simulations were based on the immigration-birth representation of the Hawkes process~\cite{209288c5-6a29-3263-8490-c192a9031603, laub_hawkes_2025}. Immigrant events were sampled from the time-varying exogenous intensity using the Lewis-Shedler thinning algorithm~\cite{lewis_shedler_1979}. Under M2, each event generated a Poisson distributed number of offspring with mean $n$, and offspring delays followed an exponential distribution with rate $\beta_H$. The offspring generation procedure was applied recursively to obtain the complete self-exciting event sequence. The resulting continuous-time event timestamps were aggregated into five-minute bins. We then applied the same discrete-time Bayesian inference and model comparison pipeline used for the empirical TikTok data. This procedure assessed the framework's ability to identify the data-generating model and recover key Hawkes parameters from temporally aggregated observations.

We assessed the reliability of each Bayesian fit using standard MCMC diagnostics. A fit was considered valid when all conditions were satisfied: (i) The maximum convergence diagnostic $\hat R$ (Gelman-Rubin convergence~\cite{10.1214/20-BA1221}) across all the parameters was less than or equal to 1.01; and (ii) The minimum bulk and tail effective sample sizes (ESS) were at least 100. Parameter recovery was evaluated using only simulations for which the corresponding model fit satisfied these criteria.

To evaluate model discrimination, we compared M1 and M2 using the difference in expected log predictive density ($\Delta$ELPD). A comparison was considered inconclusive when the absolute ELPD difference did not exceed twice its standard error, $|\Delta\mathrm{ELPD}| \leq 2\,\mathrm{SE}(\Delta\mathrm{ELPD})$. Otherwise, the model with the higher ELPD was selected. A model comparison was considered valid only when both model fits satisfied the MCMC convergence criteria, their ELPD estimates were finite, and no LOO diagnostic warnings were reported. The valid comparison rate was calculated as the proportion of model comparisons satisfying these criteria. The inconclusive rate was calculated as the proportion of valid comparisons for which the absolute ELPD difference did not exceed twice its standard error.

To evaluate parameter recovery, we compared the posterior estimates obtained from the discrete-time model with the corresponding reference values from the continuous-time generating process. For each parameter $\theta$, we computed the mean bias and root mean squared error (RMSE) across valid simulation replicates:

\begin{equation}
    \mathrm{Bias}(\hat{\theta})
    =
    \frac{1}{R}
    \sum_{r=1}^{R}
    (\hat{\theta}_r-\theta_{\mathrm{true}}),
\end{equation}

\begin{equation}
    \mathrm{RMSE}(\hat{\theta})
    =
    \sqrt{
    \frac{1}{R}
    \sum_{r=1}^{R}
    (\hat{\theta}_r-\theta_{\mathrm{true}})^2
    }.
\end{equation}

Here, $R$ is the number of valid simulation replicates, $\hat{\theta}_r$ is the posterior point estimate for replicate $r$, and $\theta_{\mathrm{true}}$ is the corresponding reference value. We also evaluated posterior interval coverage at nominal credibility levels of 50\%, 80\%, 90\%, and 95\%. Coverage was defined as the proportion of valid replicates for which the reference value was contained within the corresponding posterior credible interval:

\begin{equation}
    \mathrm{Coverage}_{X}
    =
    \frac{1}{R}
    \sum_{r=1}^{R}
    \mathbb{I}
    \left(
    \theta_{\mathrm{true}}
    \in CI_{X,r}
    \right),
\end{equation}

where $CI_{X,r}$ denotes the posterior credible interval at level $X$ for replicate $r$. These metrics allowed us to assess both systematic estimation errors and the calibration of posterior uncertainty when inferring continuous-time dynamics from temporally aggregated observations.

\subsection{Visual content recurrence analysis}

To examine whether short timescale publication dynamics were accompanied by the recurrence of visually similar videos, we constructed a visual-similarity graph and evaluated the temporal ordering of the connected videos against a day permutation null.

Each video was represented by the embedding of a frame extracted at 20\% of the video duration. Embeddings were centered using a common reference mean and normalized, such that the inner product between two embeddings corresponded to their cosine similarity. The similarity threshold was calibrated using an independent sample of TikTok videos. We randomly sampled 200,000 pairs from an external collection and defined the primary threshold \(s^{*}\) as the 99.9th percentile of their cosine similarity distribution. Consequently, two study videos \(i\) and \(j\) were considered visually similar when $s_{ij} \geq s^{*}$.

We constructed an undirected graph in which nodes represented videos and edges connected pairs with cosine similarity at or above $s^{*}$. We then identified the largest connected component.

To quantify temporal recurrence, videos were ordered by publication time, $t_1\leq t_2\leq\cdots\leq t_N$. For each video $i$, we identified its most recent earlier visually similar video, denoted by $j_i^{*}$, satisfying $t_{j_i^{*}}<t_i$ and $s_{ij_i^{*}}\geq s^{*}$. The corresponding recurrence lag was defined as $\Delta_i^{\mathrm{sim}}=t_i-t_{j_i^{*}}$. When no earlier visually similar video existed, the recurrence lag was set to infinity. For each temporal window $w\in\{0.5,1,3,6,12,24\}\ \mathrm{hours}$, the observed recurrence fraction was calculated as 
\begin{equation}
    R_{\mathrm{obs}}(w) = \frac{1}{N-1} \sum_{i=2}^{N} \mathbb{I} \left( \Delta_i^{\mathrm{sim}}\leq w \right). 
\end{equation}
Here, $N$ denotes the total number of videos.
To determine whether visually similar videos were more temporally concentrated than expected from the daily publication pattern, we used a day permutation null. Within each calendar day, video representations were randomly reassigned among the observed publication timestamps. This procedure preserved the number and timing of publications, the set of videos appearing on each day, the daily visual composition, and the visual-similarity graph, while disrupting the specific within-day ordering of visually related videos. The recurrence fraction was recalculated for each of $B=1000$ permutations, producing a null distribution $\{R_{\mathrm{null}}^{(b)}(w)\}_{b=1}^{B}$.

Effective visual recurrence was defined as 

\begin{equation}
    E(w) = \frac{ R_{\mathrm{obs}}(w) }{ \operatorname{median}_{b} R_{\mathrm{null}}^{(b)}(w) }.
\end{equation}
 
Values above one indicate greater recurrence than expected under random within-day ordering, whereas values below one indicate lower recurrence than expected. The permutation \(p\)-value was calculated as 

\begin{equation}
    p_{\mathrm{perm}}(w) = \frac{ 1+ \sum_{b=1}^{B} \mathbb{I} \left[ R_{\mathrm{null}}^{(b)}(w) \geq R_{\mathrm{obs}}(w) \right] }{ B+1 },
\end{equation}
The effective visual recurrence quantifies the relative magnitude of the observed-to-null difference, whereas the permutation \(p\)-value quantifies how unusual the observed recurrence is under the null distribution.

For the substantially larger DANA dataset, constructing the complete pairwise-similarity matrix was computationally infeasible. We therefore constructed a sparse approximate nearest-neighbor graph using Hierarchical Navigable Small World (HNSW)~\cite{malkov2018efficientrobustapproximatenearest} implemented in the Facebook AI Similarity Search (Faiss) library~\cite{douze2024faiss}, over the normalized embeddings. For each video, the \(K\) nearest neighbors were retrieved, and only edges whose cosine similarity exceeded the same externally calibrated threshold \(s^{*}\) were retained. Connected components and temporal predecessors were then calculated directly from the sparse edge list and visual recurrence was then computed using the same procedure.

%% file: sections/results.tex
\FloatBarrier
\section{Results}
\label{sec_results}

This section begins with an exploratory analysis of publication activity, followed by validation of the modeling framework. We then compare the predictive performance of the models and examine the inferred parameters. Finally, we assess sensitivity to the specification of external shocks and investigate the temporal content recurrence of the videos.

\subsection{Exploratory analysis}

\begin{figure}[h!]
    \centering
    \includegraphics[width=0.85\linewidth]{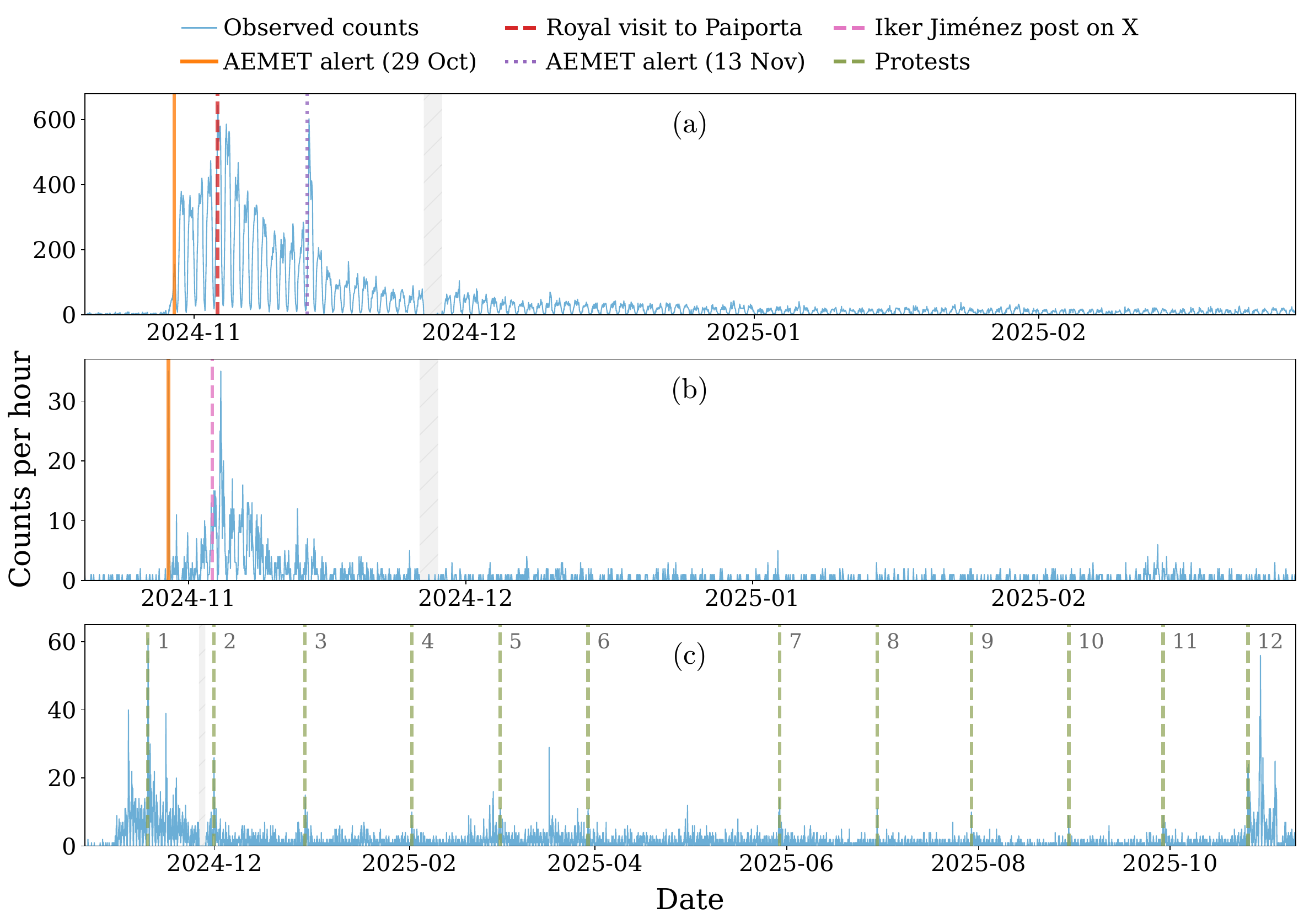}
    \caption{Temporal evolution of TikTok activity across the three case studies. Hourly counts of posted TikTok videos for (a) general DANA-related content, (b) the Bonaire parking narrative, and (c) the Mazón protest mobilization. Vertical lines mark documented external events that provide temporal context for the observed activity, including weather alerts issued by the Spanish State Meteorological Agency (AEMET) on October 29 and November 13, 2024, the royal visit to Paiporta, and an X post about the Bonaire parking garage. In panel (c), vertical lines indicate documented protest events listed in Table~\ref{protests_dates} of Appendix~\ref{appendix_protests}. The grey-shaded region indicates a period of missing data.}
    \label{fig:counts_datasets}
\end{figure}

Publication activity, aggregated into hourly bins, followed different temporal patterns across the three narratives (Fig.~\ref{fig:counts_datasets}). General DANA-related activity exhibits a large increase following the disaster, reaching its maximum several days after the initial event. The Bonaire series displays a more gradual increase and decline during the first days of the crisis, while the Mazón protests data shows sustained activity with small peaks throughout the series.

We are interested in studying the nature and dynamics of this activity. All three narratives emerged in response to the DANA event that occurred on 29 October 2024 in Valencia, Spain. The primary documented external shock for DANA and Bonaire was the emergency alert issued on 29 October. Additional documented events coincided with secondary peaks in the observed activity. For DANA, these included the institutional visit to Paiporta~\cite{efe_tension_nodate}, and a subsequent emergency warning regarding the return of severe weather conditions~\cite{noauthor_aviso_nodate}. For Bonaire, a post by television presenter Iker Jiménez on X (Twitter), claiming that there were numerous bodies in the parking garage, coincided with a secondary peak in activity~\cite{elplural2024bonaire}. The Mazón protest series contained repeated peaks associated with documented demonstrations calling for the regional president's resignation.

\begin{figure}[h!]
    \hspace{1.5cm} (a) DANA \hspace{2.7cm} (b) Bonaire \hspace{2.5cm} (c) Mazón \\
    \centering
    \includegraphics[width=0.85\linewidth]{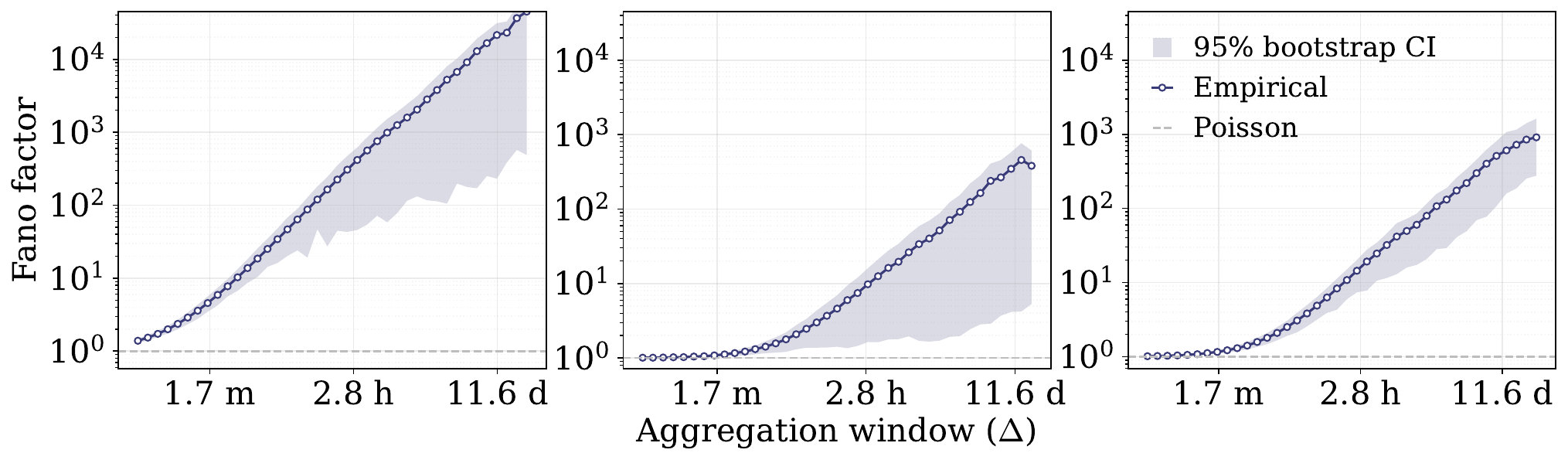}
    \caption{Multiscale Fano factor of empirical publication activity, calculated over non-overlapping temporal windows. Shaded bands represent 95\% confidence intervals obtained using a circular moving block bootstrap, preserving short-range temporal dependence within resampled blocks. The horizontal dashed line indicates the homogeneous Poisson reference ($F=1$).}
    \label{multiscale_fano}
\end{figure}

We first quantified the temporal dispersion of publication activity by computing the Fano factor across multiple scales (Fig.~\ref{multiscale_fano}). General DANA activity shows overdispersion at timescales of a few seconds, while in Bonaire and Mazón, clustering emerges later, at approximately the 15-minute scale. However, this overdispersion does not uniquely indicate self-excitation: in a nonstationary process, variation in the underlying rate across windows can also produce \(F(\Delta)>1\). Consequently, the empirical curves are used here as a descriptive step that motivates, but do not determine, the identification of the generative model. 

\subsection{Validation of the Bayesian inference framework}

Temporal clustering in observed data can arise from exogenous activity or self-exciting dynamics. Distinguishing between these mechanisms requires first assessing whether Bayesian model comparison can reliably identify self-excitation from observations.

To validate the discrete-time framework, we generated continuous-time event sequences under both models. The simulated events were aggregated into five-minute bins and analyzed using the same inference and model comparison pipeline applied to the empirical TikTok data. The simulation scenarios were chosen to represent parameter configurations relevant to the empirical observations, varying the branching ratio $n$ and Hawkes decay rate $\beta_H$. The validation procedure is described in Methods, and the complete results are reported in the Appendix~\ref{app:validation}.

Among valid comparisons, M2 was favored across scenarios containing self-excitation. In these cases, the ELPD differences were sufficiently large to indicate that the framework could distinguish self-exciting dynamics from the alternative model with exogenous shocks. However, the proportion of valid comparisons (requiring valid fits for both M1 and M2) varied substantially across scenarios, ranging from 10\% to 59\%. When the data were generated under the exogenous model (M1), 63.6\% of valid comparisons were inconclusive, with a mean $\Delta$ELPD of -4.1. This indicates that the framework frequently provided insufficient evidence to distinguish the two models in the absence of self-excitation.

Beyond model comparison, we evaluated whether the discrete-time approximation could recover the main parameters characterizing self-excitation. Table~\ref{tab:hawkes_recovery_summary} summarizes the results for the effective branching ratio $n_{\mathrm{eff}}$ and the Hawkes timescale $\tau_H$. The inferred effective branching ratio was recovered with a small negative bias, ranging from -0.015 to -0.001. However, the coverage of the 95\% credible intervals varied between 67.1\% and 93.3\%, with the lowest coverage observed in the DANA-like scenario. The Hawkes timescale $\tau_H$ also showed a small estimation bias, with 95\% posterior interval coverage ranging from 89.2\% to 96.0\%. A complete evaluation is provided in Table~\ref{tab:parameter_inference_validation} in the Appendix.

The recovery of the continuous-time excitation amplitude $\alpha_H$ was more sensitive to the discrete-time approximation, particularly in the DANA-like scenario, where its 95\% posterior coverage decreased to 1.3\%. This low coverage is consistent with the discrepancy between the continuous-time and discrete-time parameterizations. In the fitted model, the excitation amplitude is derived from the inferred effective branching ratio and decay rate (Eq.~\ref{neff}), whereas the generating continuous-time process satisfies Eq.~\ref{n_cont}.

In this scenario, the relatively large decay rate ($\beta_H=45$) leads to an appreciable difference between these expressions at the five-minute resolution. The inferred discrete-time amplitude may therefore be systematically shifted relative to the continuous-time generating value. When this discrepancy is large compared with posterior uncertainty, credible intervals may fail to contain the continuous-time parameter, resulting in substantial undercoverage. This does not necessarily imply inadequate posterior uncertainty within the fitted discrete-time model, but highlights the limitations of interpreting its excitation amplitude as a continuous-time quantity.

Overall, the validation indicates that the five-minute discrete-time framework can identify self-exciting dynamics and recover their principal characteristics with limited bias in the tested scenarios. Nevertheless, the reliability of model comparison and the recovery of continuous-time excitation parameters remain sensitive to the underlying temporal dynamics.

\begin{table}[h!]
\centering
\small
\caption{
Recovery of the principal Hawkes quantities from continuous-time simulations aggregated into five-minute bins. Bias, RMSE, and coverage were calculated across valid M2 fits. Coverage corresponds to 95\% posterior credible intervals. The valid M2 fit rate indicates the proportion of simulations for which the M2 fit satisfied the MCMC convergence criteria. Each model was fitted using two chains, with 500 tuning iterations and 500 posterior draws per chain.
}
\begin{tabular}{llcccccc}
\toprule
Scenario & &Valid M2 fits &Bias $n_{\mathrm{eff}}$ &RMSE $n_{\mathrm{eff}}$ &Cov. $n_{\mathrm{eff}}$ &Bias $\tau_H$ &Cov. $\tau_H$ \\
\midrule
M2 DANA& (n = 0.8, $\beta_H$=45) & 76\% & -0.015 & 0.018 & 67.1\% & 0.000 & 94.7\% \\
M2 central    & (n = 0.6, $\beta_H$=20)  & 86\% & -0.008 & 0.023 & 91.9\% & -0.000 & 91.9\% \\
M2 fast       & (n = 0.5, $\beta_H$=30)  & 74\% & -0.011 & 0.025 & 86.5\% & 0.000 & 89.2\% \\
M2 slow       & (n = 0.5, $\beta_H$=10)  & 91\% & -0.008 & 0.035 & 92.3\% & -0.002 & 91.2\% \\
M2 strong     & (n = 0.8, $\beta_H$=20) & 75\% & -0.004 & 0.015 & 93.3\% & -0.000 & 96.0\% \\
M2 weak       & (n = 0.25, $\beta_H$=20) & 86\% & -0.001 & 0.032 & 93.0\% & 0.001 & 95.3\% \\
\bottomrule
\end{tabular}
\label{tab:hawkes_recovery_summary}
\end{table}

\FloatBarrier
\subsection{Predictive model comparison}
%


We fitted the three nested models using the Python library \texttt{PyMC} and examined the posterior inference diagnostics to assess model convergence. Model comparison was performed using a temporal bin width of five minutes.

For general DANA and Bonaire, we used a single external shock corresponding to the emergency alert. We allowed the exact shock onset time to be inferred using a prior distribution with a standard deviation of 4.8 hours, since the impact of the flooding did not necessarily coincide exactly with the emergency alert. For the protests against Mazón, we used the documented demonstrations as multiple external shocks, as we were interested in the temporal effect of the activity associated with each of them. In this case, the exact shock times were not inferred, instead, they were kept fixed. Preliminary fits that allowed shocks to vary resulted in poor convergence due to trade-offs between shock onset and decay duration. Here, the objective was to estimate the associated temporal effects of the recurring demonstrations rather than rediscover their dates.

The model comparison results are presented in Table~\ref{tab:MC_datasets_res1}. Based on the $\Delta\text{ELPD}$ values, M2 is preferred for all datasets, indicating that the modeled external shocks and seasonal components did not fully account for the observed short-term temporal dependence.

\begin{table}[h!]
\centering
\small
\caption{Model comparison for the three datasets. The MCMC fitting used: 1200 posterior draws, 1500 tuning iterations, and 4 chains. $\Delta\text{ELPD}_{2,1}$ is the difference in expected log pointwise predictive density (ELPD) between M2 and M1. $n_{\text{eff}}$ is the effective branching ratio estimated within the discrete-time approximation, $\tau_H$ is the Hawkes decay timescale. $\text{max}(\hat{R})$ is the maximum value of the $\hat{R}$ diagnostic tests for lack of convergence of MCMC sampling chains, across all inferred M2 parameters. $\text{min}(\text{ESS})$ is the minimum effective sample size across the posterior parameter estimates.}
\begin{tabular}{lccccccc}
\toprule
Narrative & Model & $\Delta$ELPD$_{2,1}$ & $n_{\text{eff}}$ & $\tau_H$ (h) & {\footnotesize$\text{max}(\hat{R})$} &  {\footnotesize $\text{min}(\text{ESS})$}\\
\midrule
DANA & M2 & 7600.0 $\pm$ 280.0 & 0.820 $\pm$ 0.007 [0.81, 0.83] & 0.52 $\pm$ 0.01 [0.50, 0.53] & 1.0 & 1334 \\
Bonaire & M2 & 400.0 $\pm$ 34.0 & 0.66 $\pm$ 0.02 [0.62, 0.7] & 1.22 $\pm$ 0.09 [1.09, 1.41] & 1.0 & 4817 \\
Mazón & M2 & 3100.0 $\pm$ 110.0 & 0.69 $\pm$ 0.01 [0.68, 0.71] & 1.17 $\pm$ 0.04 [1.09, 1.20] & 1.0 & 2265\\
\bottomrule
\end{tabular}
\label{tab:MC_datasets_res1}
\end{table}

Across the three cases studied, the endogenous component differed in strength and persistence. General DANA-related activity showed the largest branching ratio $n_{\text{eff}}^{\text{DANA}}\approx 0.82$ and the shortest Hawkes decay time, $\tau_{H}^{\text{DANA}} \approx0.52$ hours. Bonaire showed a lower branching ratio $n_{\text{eff}}^{\text{Bonaire}}= 0.66$ and a longer decay time of approximately 1.22 hours. For Mazón protests, the estimated branching ratio is 0.69 and the decay time was 1.17 hours. The complete inference summaries and diagnostics are provided in the Appendix~\ref{model_comparison_section}.

Fig.~\ref{fig:endo_evolution} shows the endogenous intensity fraction over time for the three datasets. We observe that the DANA dataset consistently exhibits the highest endogenous intensity fraction. The peak in publication activity is consistent with being driven by exogenous activity.

\begin{figure}[h!]
    \centering
    \includegraphics[width=0.85\linewidth]{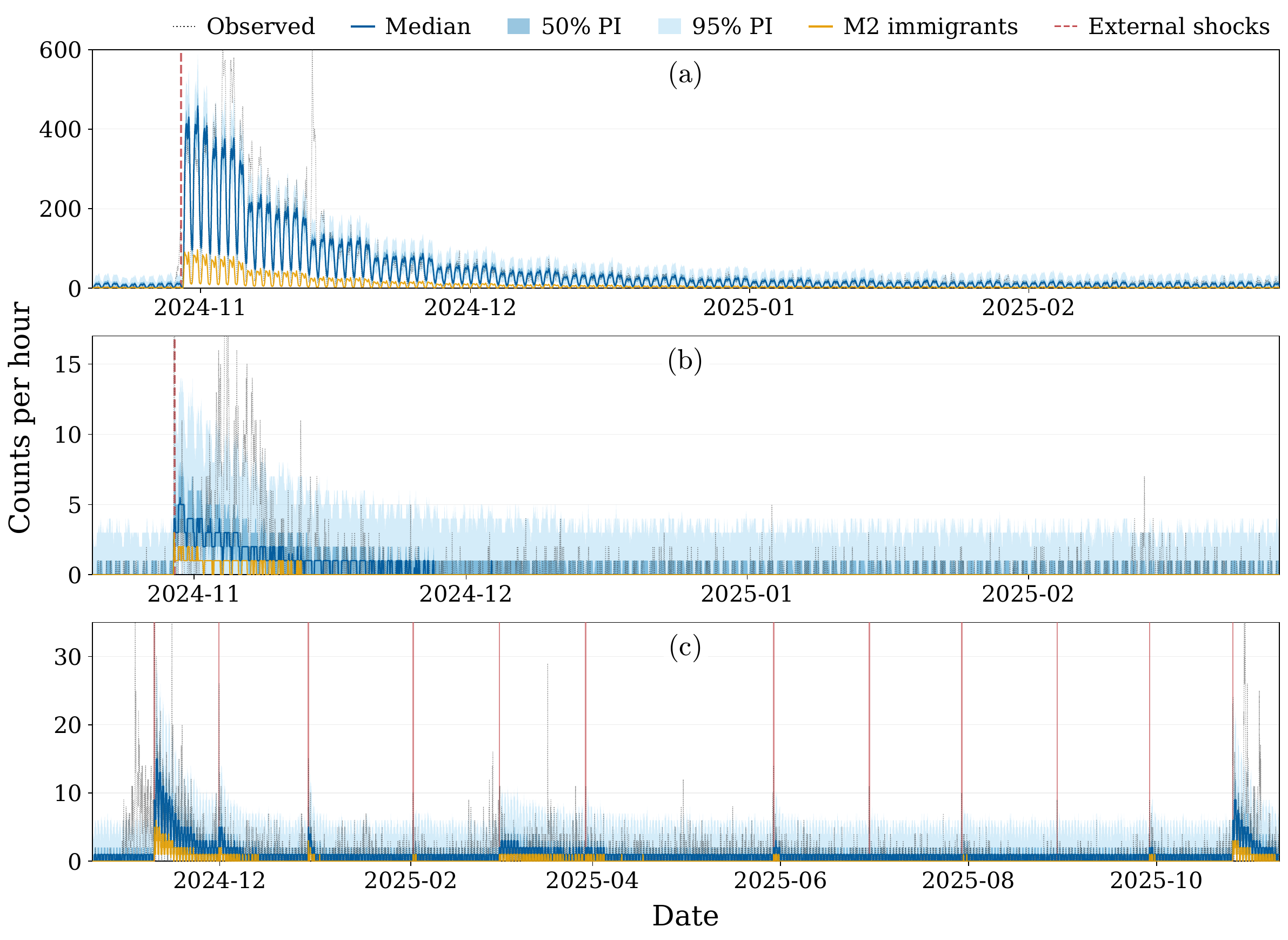}
    \caption{Continuous-time posterior predictive simulations of hourly video publication counts for (a) DANA, (b) Bonaire, and (c) Mazón protests. Simulations were generated from 500 posterior draws of models fitted to five-minute binned counts and subsequently aggregated into hourly bins. Black lines show observed counts, blue lines indicate posterior predictive medians, and orange lines represent the median number of exogenous immigrant events simulated under M2. Dark and light blue shaded regions indicate the central 50\% and 95\% posterior predictive intervals, respectively. Red vertical lines indicate modeled external shocks, with inferred onsets for DANA and Bonaire (dashed) and fixed demonstration times for Mazón protests (solid). }
    \label{fig:posterior_predictive_datasets}
\end{figure}

Finally, Fig.~\ref{fig:posterior_predictive_datasets} shows the posterior predictive activity for the different datasets. Overall, the posterior predictive series reproduce the observed activity, although the peaks are underestimated. This indicates that the fitted models captured the dominant temporal structure but were unable to fully reproduce the most pronounced bursts.
\begin{figure}[h!]
    \centering
    \includegraphics[width=0.75\linewidth]{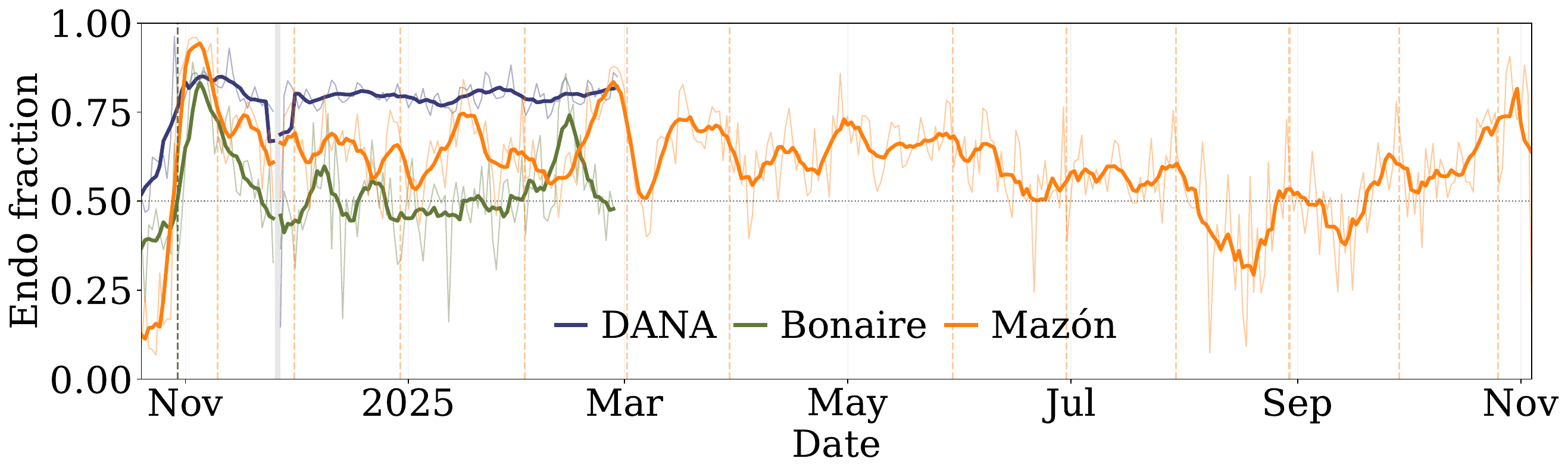}
    \caption{Endogenous fraction of TikTok publication intensity over time for the three datasets. Exogenous and endogenous intensities were aggregated into daily bins, and the posterior median of the endogenous fraction was calculated for each day. The resulting series were smoothed using a centered 7-day rolling mean. Vertical lines mark external shocks included in the models. The grey-shaded region indicates missing data.}
    \label{fig:endo_evolution}
\end{figure}



\subsection{Sensitivity to external shock specification}

To assess whether the self-exciting component was absorbing omitted external shocks, we repeated the Bonaire analysis after adding a second documented external event: a widely circulated social media post concerning alleged deaths in the Bonaire parking garage. 

Including the second shock reduced the effective branching ratio from 0.66 $\pm$  0.02 [0.62, 0.7] to 0.47 $\pm$ 0.03 [0.42, 0.52], while the decay time remained similar, changing from 1.22 $\pm$ 0.09 [1.09, 1.41] to 1.2 $\pm$ 0.1 [0.96, 1.41] hours. The predictive advantage of M2 over M1 also decreased. However, the two-shock fit exhibited poor convergence diagnostics ($\hat R_{\max}=1.42$, $\mathrm{ESS}_{\min}=8$), limiting the reliability of these comparisons. A similar reduction in the effective branching ratio was observed over a shorter observation period, with satisfactory convergence (see Appendix, Table~\ref{tab:MC_datasets_res_c}).

Inferring multiple shock onsets can complicate convergence, even with narrower onset priors. Similar difficulties were observed for the Mazón protest narrative when multiple shock onsets were inferred. Together, these results highlight the challenges of separating external forcing from self-excitation when multiple external events are modeled.

\subsection{Content recurrence analysis}

To examine whether the temporal self-excitation identified by the Hawkes model was accompanied by the recurrence of visually similar content, we analyzed the similarity of embeddings extracted from video frames. On the one hand, we were interested in studying content reuse by identifying similarity clusters. On the other hand, we wanted to examine whether visually similar videos exhibited temporal ordering (see Methods for a detailed description).

We begin by analyzing the Bonaire dataset. Upon examining randomly selected videos we observed that a particular video appeared repeatedly under different IDs. To determine the extent of this content reuse, specifically concerning the flooding of the parking garage, we extracted the embeddings and calculated pairwise cosine similarities. The largest connected component comprised 59 distinct videos. Qualitative inspection of representative frames further confirmed that the component contained strongly related visual content (Fig.~\ref{fig:largest_component} in the Appendix).

\begin{figure}[h!]
    \centering
    \includegraphics[width=0.75\linewidth]{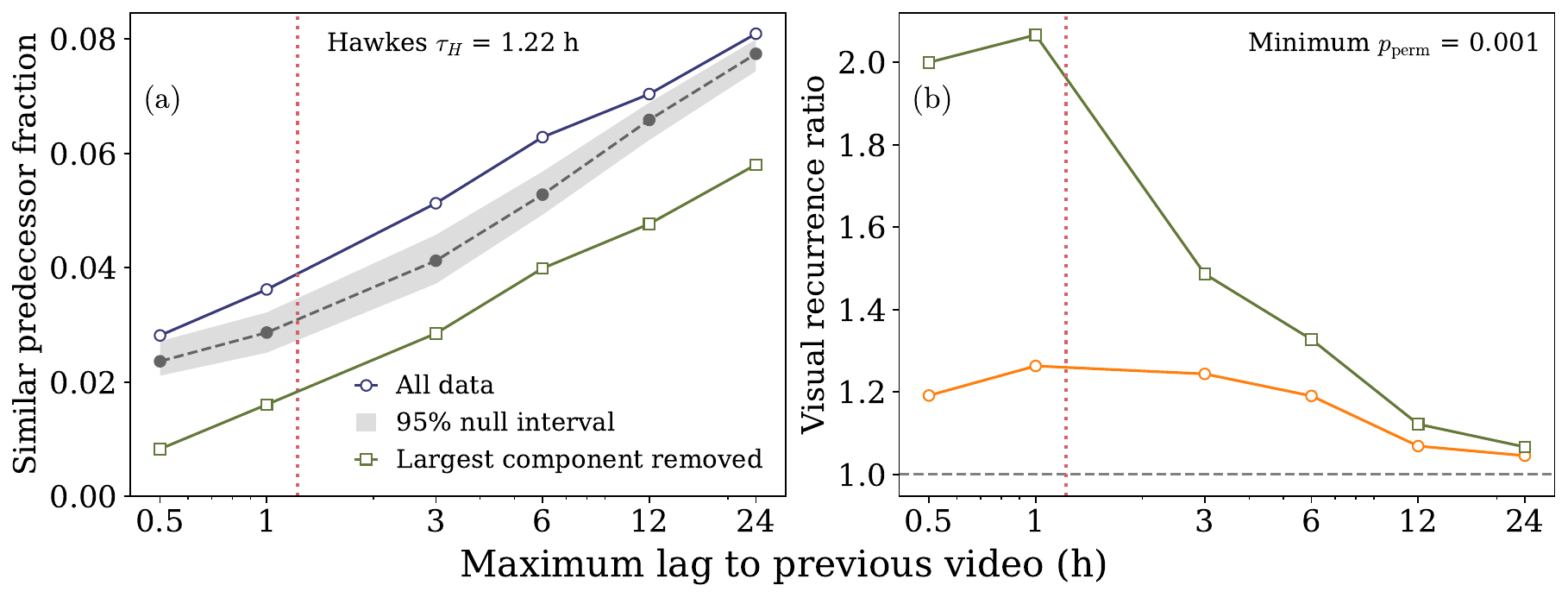}
    \caption{Visual content recurrence in the Bonaire misinformation narrative. (a) Observed fraction of videos with a visually similar predecessor within each temporal window, compared with the median and 95\% interval of the within-day permutation null. The observed recurrence is also shown after removing the largest connected component. (b) Visual recurrence ratio, defined as the observed recurrence fraction divided by the median of the corresponding permutation null, for the complete dataset and after removing the largest component. The horizontal dashed line indicates equality with the null median. The vertical dotted lines indicate the inferred Hawkes decay timescale, $\tau_H$. Visual similarity was defined using a threshold corresponding to the 99.9th percentile of the cosine-similarity distribution obtained from an independent sample of TikTok videos.}
    \label{fig:bonaire_recurrence}
\end{figure}

Regarding temporal patterns, we identified an excess recurrence of visually similar content at short time lags (Fig.~\ref{fig:bonaire_recurrence}). Within a one-hour window, 3.62\% of the videos had a visually similar predecessor published during the preceding hour, compared to a null median of 2.87\%. This corresponds to a recurrence ratio between observed and null of 1.26. None of the 1,000 within-day permutations produced a recurrence fraction equal to or greater than the observed value for this window (\(p_{\mathrm{perm}}<0.001\)). The recurrence ratio remained above one at three and six hours but progressively approached the null expectation at twelve and twenty-four hours. 

Removing the 59 videos from the largest connected component reduced the observed one-hour recurrence from 3.62\% to 1.61\%, showing that the dominant visual content accounted for a substantial share of the absolute short-lag recurrence. However, the null expectation for the reduced dataset also decreased, from 2.87\% to 0.78\%. Consequently, the remaining recurrence was still greater than expected under the corresponding null. The higher ratio after removing the components does not indicate that more recurrence was present. Absolute recurrence was lower, but the remaining recurrence was more pronounced relative to the much lower expectation under the reduced null model. Thus, the largest component contributed substantially to the amount of recurrent content but did not fully account for its temporal concentration.

\begin{figure}[h!]
    \centering
    \includegraphics[width=0.75\linewidth]{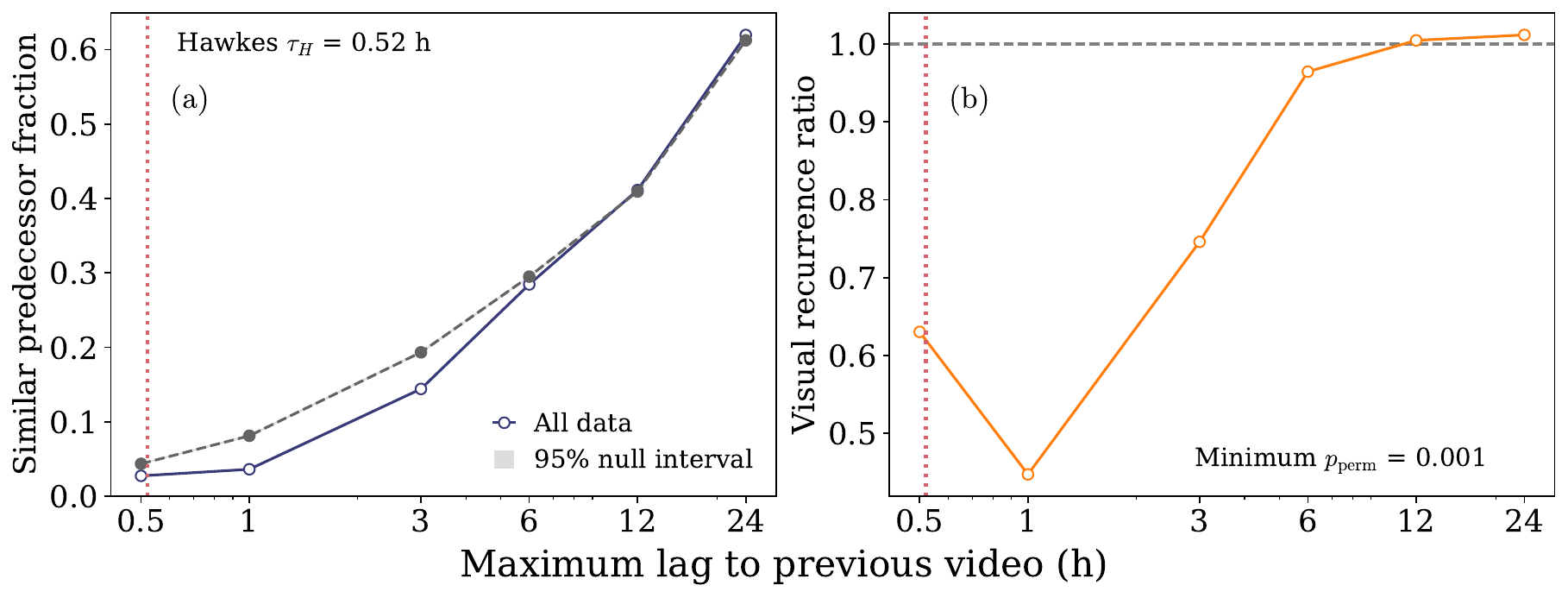}
    \caption{Visual content recurrence in the general DANA dataset. (a) Observed fraction of videos with a visually similar predecessor within each temporal window, compared with the median and 95\% interval of the within-day permutation null. (b) Visual recurrence ratio, defined as the observed fraction divided by the median null fraction. The horizontal dashed line indicates equality with the null median, while the vertical dotted line marks the inferred Hawkes decay timescale, $\tau_H$.}
    \label{fig:dana_recurrence}
\end{figure}

The DANA dataset showed a different pattern (Fig.~\ref{fig:dana_recurrence}). Within one hour, 3.65\% of videos had a visually similar predecessor, compared with a null median of 8.14\%, resulting in a recurrence ratio of 0.45. Recurrence remained below the null at three hours and approached it by six hours. Thus, visually related videos were present within the same days but were less concentrated at short intraday lags than expected under random within-day ordering. The largest retrieved connected component contained 765 videos, representing less than 1\% of the analyzed dataset. Removing this component did not produce substantial changes in the observed and null recurrence curves, indicating that the reduced short-lag recurrence was not driven by a single dominant visual component.

In contrast to the general DANA results, the Bonaire narrative showed an excess of short-lag visual recurrence and contained a dominant visual component. This difference indicates that temporal self-excitation does not necessarily involve the rapid reuse of visually similar content. In the general DANA dataset, the inferred short-timescale amplification was not accompanied by a higher recurrence ratio of visually similar videos, which is consistent with more visually heterogeneous content production. In Bonaire, by contrast, temporal amplification coincided with the short-lag recurrence of visual material associated with a more specific narrative. 

%% file: sections/discussion.tex
\FloatBarrier
\section{Discussion}
\label{sec_discussion}

{
This study investigated whether TikTok publication activity during the DANA crisis could be explained by external shocks alone or whether its dynamics also required short-term temporal dependence. Across the three narratives, the self-exciting model provided a better predictive description than models including only baseline intensity, seasonality, and the specified external shocks. 

The fitted self-exciting dynamics differed across narratives. General DANA activity exhibited the strongest estimated temporal amplification and the shortest Hawkes decay timescale, whereas Bonaire and the Mazón protests showed weaker but more persistent dependence. These differences highlight variation in the strength and persistence of temporal amplification across narratives. For DANA, the combination of a high effective branching ratio and a short decay timescale was consistent with intense but rapidly decaying feedback. The fitted exogenous response was also substantial and more persistent, suggesting that sustained external attention and short-term amplification operated simultaneously. Bonaire exhibited weaker but more persistent self-excitation, while the Mazón protest narrative combined repeated mobilization events with short-term temporal dependence.

}

{
The self-exciting component should be interpreted as temporal amplification rather than direct evidence of interpersonal contagion. This dependence may arise from several mechanisms, including responses to other videos, participation in trends, and algorithmically mediated exposure. Publication timestamps alone cannot distinguish among these mechanisms. Furthermore, the inferred amplification depends on the specification of external shocks, as omitted events may be partially absorbed by the Hawkes component. The Bonaire sensitivity analysis illustrates this sensitivity: adding a second documented shock reduced the effective branching ratio, while the Hawkes decay timescale remained comparatively stable.

The visual recurrence analysis provides a complementary perspective on these temporal dynamics. In Bonaire, visually similar videos appeared at short time lags more frequently than expected under the permutation null. The narrative also contained a dominant visual component, whose removal reduced the absolute level of short-lag recurrence. Nevertheless, recurrence remained high relative to the corresponding null model for the reduced dataset, indicating that the temporal concentration was not entirely explained by a single repeated visual family. General DANA activity showed a different pattern. Despite strong short-term temporal dependence, visually similar frames were less concentrated than expected under the permutation null. Removing the largest visual component did not materially alter this pattern. Together, these findings suggest that temporal self-excitation does not necessarily correspond to rapid visual-content reuse. In Bonaire, temporal amplification coincided with recurrent visual material associated with a specific false narrative, whereas DANA exhibited more visually heterogeneous content production. 

}

{

Previous studies have distinguished between external forcing and endogenous amplification in social media activity. \citet{10.1073/pnas.0803685105} classified collective attention bursts according to their relaxation signatures, while subsequent work applied Hawkes processes and self-exciting generalized linear models to observable cascades~\cite{rizoiu2017tutorialhawkesprocessesevents}, hashtags~\cite{PhysRevE.98.052304}, and other diffusion-related events. These studies showed how aggregate temporal patterns can help distinguish externally initiated attention from internally sustained activity.

Our study extends this approach to TikTok video publication, where explicit diffusion links are often unavailable. This distinction is particularly relevant on algorithmically curated platforms. Recent work has shown that TikTok's recommendation system can rapidly reinforce interest-aligned content~\cite{baumann_dynamics_2026}. Such reinforcement may contribute to the observed temporal dependence, although it cannot be distinguished from other sources of shared attention using publication timestamps alone.
}


{
A central contribution of this study is the combination of predictive model comparison, simulation-based validation, and visual-content recurrence analysis. The Bayesian framework quantifies uncertainty in the exogenous and self-exciting components, while predictive model comparison evaluates whether self-excitation improves the description of activity beyond the specified external drivers. Simulation-based validation showed generally small biases in parameter estimates and reasonable credible interval coverage for several parameters, while revealing limitations associated with the discrete-time approximation. The validation also examined the relationship between the discrete-time effective discrete branching ratio and its continuous-time counterpart. The five-minute resolution represented a practical compromise between temporal fidelity and computational tractability, although the approximation became less accurate as the Hawkes timescale approached the bin width.

}


{

This study has several limitations. 
First, the decomposition of publication intensity into exogenous and self-exciting components depended on the specification of external shocks. The Bonaire sensitivity analysis showed that the estimated branching ratio was not invariant to changes in the exogenous specification. Moreover, joint estimation of shock onsets, amplitudes, and decay timescales can lead to poor parameter identifiability, particularly when multiple external events are included.
Second, the model uses exponential decay functions for both external-shock responses and self-excitation. This choice provides a simpler mathematical framework, but actual crisis-related activity may exhibit more complex dynamics, including temporal responses operating across multiple timescales. 
Third, publication counts were aggregated into five-minute bins, thereby removing the exact ordering of events within each bin. Consequently, parameter estimates are sensitive to the accuracy of the discrete-time approximation, which we assessed through continuous-time simulations.
Fourth, a supplementary continuous-time posterior predictive assessment of multiscale dispersion (Appendix~\ref{sec:fano_posterior},  Fig.~\ref{fig:fano_posterior}) showed that both models captured the qualitative increase in the empirical Fano factor with aggregation scale. For general DANA activity, the empirical values showed substantial overlap with the posterior predictive intervals. However, for Bonaire and Mazón protests, both models generally underestimated the observed dispersion, although M1 provided a closer approximation than M2. These discrepancies suggest that additional temporal heterogeneity or overdispersion may not be fully captured by the current model specifications. Future extensions could incorporate stochastic fluctuations in the exogenous intensity or a more flexible
likelihood.
Finally, the analyzed TikTok datasets are limited to publicly available videos retrieved through the TikTok Research API under specific search criteria and therefore do not necessarily represent the content to which users were exposed.

}




{

By comparing three narratives arising from the same disaster, this study shows that temporal amplification varied across forms of crisis-related activity. The estimated strength and timescale of temporal amplification, as well as its association with recurrent visual content, differed between general disaster attention, misinformation, and political mobilization. The results support the use of Hawkes models as descriptive tools for quantifying short-term temporal dependence, while emphasizing that the inferred self-exciting component depends on the modeled external drivers and does not, by itself, identify a specific causal mechanism.
}

%% file: sections/declarations.tex
\section*{Author contributions}
E.R., J.V. and E.C. conceptualized the study, E.R. performed data analyses, wrote the original draft and all authors critically discussed the results, revised the paper and approved the final manuscript.

\section*{Acknowledgments}
E.R. is a fellow of Eurecat’s “Vicente Lopez” PhD grant program. E.R and J.V. acknowledge the support of the  Agència de Gestió d'Ajuts Universitaris i de Recerca (AGAUR), Generalitat de Catalunya, through the research group CODES (2025 SGR 00032). The authors thank Oriol Artime, Marta Cambronero, Jonathan Diez, Joan Hernández Tey, Aleix Nicolás Olivé and Luce Prignano from the DRI (Disinformation, Resilience, and Infrastructures) project, funded by the University of Barcelona, for insightful discussions that helped shape this work.

\section*{Data and code availability}
The data and code supporting this study are currently under embargo. The underlying TikTok data were collected through the TikTok Research API and remain subject to its access and sharing conditions.

\section*{Declaration of generative AI use}
During the preparation of this manuscript, the authors used Microsoft Copilot and Claude (Anthropic) to assist with language editing and selected coding tasks. All methodological decisions, analyses, and scientific interpretations were reviewed and validated by the authors, who take full responsibility for the final content.

\section*{Competing interests}
The authors declare no competing interests.

%% file: sections/supplementary.tex
\clearpage
\appendix

\section*{Supplementary Material}

\startcontents[appendix]
\printcontents[appendix]{}{1}{\section*{Contents}}

\clearpage

\section{Data and external events}


\subsection{Dataset summary}

Table~\ref{dataset_summary} summarizes the main characteristics of the three TikTok datasets analyzed in this study.

\begin{table}[h!]
\centering
\caption{Summary of the three TikTok datasets. Account region refers to the registration region returned by the TikTok Research API and not necessarily to the physical location of publication.}
\label{dataset_summary}
\begin{tabular}{lccc}
\hline
\textbf{Metric} & \textbf{DANA} & \textbf{Bonaire} & \textbf{Mazón} \\
\hline
Videos count & 131,180 & 2,740 & 13,431 \\
Unique users & 46,259 & 1,281 & 3,669 \\
Video date range & 
2024/10/20 - 2025/03/01 &
2024/10/20 - 2025/03/01 &
2024/10/20 - 2025/11/10 \\
Comments count & 8,141,619 & 245,044 & 1,133,649 \\
Account regions & Spain & Spain & Worldwide \\
\hline
\end{tabular}
\end{table}

\subsection{Chronology of protests}
\label{appendix_protests}
The dates and reported attendance figures of the twelve recurrent demonstrations calling for Carlos Mazón's resignation were compiled from news reports and are summarized in Table~\ref{protests_dates}.

\begin{table}[h!]
\centering
\caption{Chronology of the twelve major demonstrations calling for Carlos Mazón's resignation following the October 2024 DANA floods in Valencia. Attendance figures are based on contemporary news reports, with the corresponding sources indicated for each event.}
\label{protests_dates}
\begin{tabular}{cccc}
\hline
\textbf{Number} & \textbf{Date} & \textbf{People} & \textbf{Source} \\
\hline
1 & 2024-11-09 & 130,000 & \href{https://www.eldiario.es/comunitat-valenciana/protesta-masiva-toma-centro-valencia-negligencias-dana-personas-han-muerto-gestion-mazon_1_11805618.html}{elDiario.es} \\
2 & 2024-11-30 & 100,000 & \href{https://www.eldiario.es/comunitat-valenciana/segunda-manifestacion-tres-semanas-valencia-grito-unanime-mazon-dimision_1_11865990.html}{elDiario.es} \\
3 & 2024-12-29 & 80,000 & \href{https://www.eldiario.es/comunitat-valenciana/miles-personas-exigen-tercera-vez-valencia-dimision-carlos-mazon-gestion-dana_1_11933116.html}{elDiario.es} \\
4 & 2025-02-01 & 25,000 & \href{https://elpais.com/espana/comunidad-valenciana/2025-02-01/miles-de-personas-piden-la-dimision-de-mazon-bajo-la-lluvia-en-la-cuarta-manifestacion-por-la-dana-en-valencia.html}{El País} \\
5 & 2025-03-01 & 30,000 & \href{https://www.rtve.es/noticias/20250301/manifestacion-contra-mazon-valencia-dana/16471117.shtml}{RTVE} \\
6 & 2025-03-29 & 25,000 & \href{https://www.rtve.es/noticias/20250329/profesionales-emergencias-familiares-victimas-encabezan-sexta-marcha-contra-mazon-por-dana/16513045.shtml}{RTVE} \\
7 & 2025-05-29 & 15,000 & \href{https://www.lamarea.com/2025/05/29/siete-manifestaciones-exige-a-mazon-que-se-vaya/}{La Marea} \\
8 & 2025-06-29 & 5,000 & \href{https://elpais.com/espana/comunidad-valenciana/2025-06-29/la-octava-manifestacion-contra-mazon-por-la-dana-mantiene-el-pulso-con-5000-personas-en-las-calles-de-valencia.html}{El País} \\
9 & 2025-07-29 & 1,500 & \href{https://elpais.com/espana/comunidad-valenciana/2025-07-29/centenares-de-personas-piden-la-dimision-de-mazon-en-la-primera-manifestacion-en-la-zona-cero-de-la-dana.html}{El País} \\
10 & 2025-08-29 & 2,000 & \href{https://www.rtve.es/noticias/20250829/dana-valencia-cumple-diez-meses-con-homenaje-a-victimas-otra-protesta-contra-gestion-mazon/16710489.shtml}{RTVE} \\
11 & 2025-09-28 & 5,000 & \href{https://www.rtve.es/noticias/20250928/undecima-manifestacion-gestion-dana-mazon-valencia/16747933.shtml}{RTVE} \\
12 & 2025-10-25 & 50,000 & \href{https://elpais.com/espana/comunidad-valenciana/2025-10-25/miles-de-valencianos-salen-de-nuevo-a-la-calle-para-pedir-la-dimision-de-mazon-un-ano-despues-de-la-dana.html}{El País} \\
\hline
\end{tabular}
\end{table}
\subsection{Data availability checks}
\label{data_gap_section}

We identified an apparent reduction in data availability on 26 November 2024 and conducted additional retrieval checks to investigate this issue. The tests were repeated on different dates, giving consistent results.

\begin{table}[h!]
\small
\centering
\caption{Validation tests investigating data availability on 2024-11-26.}
\label{tests0}
\begin{tabular}{llll}
\toprule
Keyword & Region & Date & Result \\
\midrule
viral    & ES        & 2024-11-25 & Results returned \\
viral    & ES        & 2024-11-26 & 0 results \\
viral    & ES        & 2024-11-27 & Results returned \\
viral    & Worldwide & 2024-11-26 & 1360 results \\
football & ES        & 2024-11-26 & 0 results \\
music    & ES        & 2024-11-26 & 0 results \\
fyp      & ES        & 2024-11-26 & 0 results \\
\bottomrule
\end{tabular}
\end{table}

These checks suggest that the absence of results on 26 November 2024 was associated with the regional filter rather than the selected keywords, although the underlying cause could not be established.

\FloatBarrier

\section{Model inference and validation}

\subsection{Simulation-based validation}
\label{app:validation}

This section presents the complete results of the simulation-based validation of the Bayesian inference framework described in the Methods section. The validation scenarios include exogenous (M1) and self-exciting (M2) processes, with generating parameters summarized in Table~\ref{tab:validation_scenarios}. Model comparison results are reported in Table~\ref{tab:model_selection_validation}, including valid comparison rates, model selection outcomes, inconclusive rates, and mean ELPD differences. 

Parameter recovery is evaluated in terms of bias, root mean squared error (RMSE), and posterior credible interval coverage at different nominal levels (Table~\ref{tab:parameter_inference_validation}). These metrics were computed across valid model fits and evaluated against the continuous-time generating parameters. They therefore also reflect discrepancies introduced by the discrete-time approximation. All models were fitted using two MCMC chains, with 500 tuning iterations and 500 posterior draws per chain. 

Valid comparison rates require both M1 and M2 to satisfy the convergence and predictive diagnostic criteria, whereas parameter recovery rates require only a valid fit of the corresponding data-generating model.

\begin{table}[h!]
\centering
\small
\caption{Model parameters used to generate the different validation scenarios.}
\begin{tabular}{ccccccc}
\toprule
Name & $\beta_0$ & $\alpha_k$ & $\tau_k$ & $s_k$ & $n$ & $\beta_H$ \\
\midrule
M1 & 3.75 & 2.89 & 36 & 10 & -- & --  \\
M2 DANA & 3.75 & 2.89 & 36 & 10 & 0.8 & 45  \\
M2 central & 3.75 & 2.89 & 36 & 10 & 0.6 & 20  \\
M2 fast & 3.75 & 2.89 & 36 & 10 & 0.5 & 30 \\
M2 slow & 3.75 & 2.89 & 36 & 10 & 0.5 & 10 \\
M2 strong & 3.75 & 2.89 & 36 & 10 & 0.8 & 20 \\
M2 weak & 3.75 & 2.89 & 36 & 10 & 0.25 & 20 \\
\bottomrule
\end{tabular}
\label{tab:validation_scenarios}
\end{table}

\begin{table}[h!]
\centering
\small
\caption{Model selection across validation scenarios. We used 100 repetitions for each validation scenario and a bin width of 5 minutes. True positive rates (TPR) and inconclusive rates were computed over valid model comparisons only.}
\begin{tabular}{ccccc}
\toprule
Scenario & Valid comparison rate & TPR & Inconclusive rate & Mean $\Delta$ELPD \\
\midrule
M1  & 55.0\% & -- & 63.6\% & -4.1 \\
M2 DANA  & 31.0\% & 100.0\% & 0.0\% & 4102.2 \\
M2 central  & 44.0\% & 100.0\% & 0.0\% & 536.9 \\
M2 fast  & 46.0\% & 100.0\% & 0.0\% & 437.6 \\
M2 slow  & 59.0\% & 100.0\% & 0.0\% & 153.7 \\
M2 strong  & 10.0\% & 100.0\% & 0.0\% & 2051.7 \\
M2 weak  & 58.0\% & 100.0\% & 0.0\% & 45.5 \\
\bottomrule
\end{tabular}
\label{tab:model_selection_validation}
\end{table}

\begin{table}[h!]
\centering
\small
\caption{Parameter inference results of the validation scenarios. Simulated in continuous time and then aggregated to 5-minute bins for the fitting. Inferred  parameters: $\beta_0$, weekly and daily Fourier coefficients (not reported here), $s_k$, $\alpha_k$, $\tau_k$, $n_{\text{eff}}$, $\beta_H$. Bias, RMSE, and posterior coverage are evaluated relative to the continuous-time generating parameters. The valid fit rate refers to the model corresponding to the data-generating process (M1 or M2), without requiring the alternative model to converge.}
\begin{tabular}{ccccccccc}
\toprule
Scenario & Parameter & Valid fit rate$^{*}$ & Bias & RMSE & 50\% cov & 80\% cov & 90\% cov & 95\% cov \\
\midrule
M1 & $\alpha_k$ & 84.0\% & 0.000 & 0.027 & 53.6 & 76.2 & 94.0 & 96.4 \\
M1 & $\beta_0$ & 84.0\% & -0.073 & 0.078 & 3.6 & 14.3 & 31.0 & 47.6 \\
M1 & $s_k$ & 84.0\% & -0.009 & 0.010 & 8.3 & 22.6 & 35.7 & 47.6 \\
M1 & $\tau_k$ & 84.0\% & -0.077 & 0.905 & 57.1 & 83.3 & 94.0 & 97.6 \\
M2 DANA & $\alpha_H$ & 76.0\% & -3.296 & 3.379 & 0.0 & 0.0 & 0.0 & 1.3 \\
M2 DANA & $\alpha_k$ & 76.0\% & -0.004 & 0.057 & 48.7 & 77.6 & 84.2 & 88.2 \\
M2 DANA & $\beta_0$ & 76.0\% & 0.076 & 0.099 & 26.3 & 52.6 & 59.2 & 71.1 \\
M2 DANA & $\beta_H$ & 76.0\% & 0.018 & 1.205 & 60.5 & 82.9 & 92.1 & 94.7 \\
M2 DANA & $n_{\text{eff}}$ & 76.0\% & -0.015 & 0.018 & 14.5 & 44.7 & 59.2 & 67.1 \\
M2 DANA & $s_k$ & 76.0\% & -0.009 & 0.011 & 13.2 & 27.6 & 44.7 & 57.9 \\
M2 DANA & $\tau_H$ & 76.0\% & 0.000 & 0.001 & 60.5 & 82.9 & 92.1 & 94.7 \\
M2 DANA & $\tau_k$ & 76.0\% & -0.299 & 2.010 & 43.4 & 72.4 & 88.2 & 89.5 \\
M2 central & $\alpha_H$ & 86.0\% & -0.471 & 0.841 & 38.4 & 62.8 & 79.1 & 84.9 \\
M2 central & $\alpha_k$ & 86.0\% & -0.011 & 0.041 & 46.5 & 76.7 & 91.9 & 93.0 \\
M2 central & $\beta_0$ & 86.0\% & 0.028 & 0.067 & 45.3 & 75.6 & 86.0 & 91.9 \\
M2 central & $\beta_H$ & 86.0\% & 0.224 & 1.378 & 43.0 & 77.9 & 88.4 & 91.9 \\
M2 central & $n_{\text{eff}}$ & 86.0\% & -0.008 & 0.023 & 41.9 & 79.1 & 84.9 & 91.9 \\
M2 central & $s_k$ & 86.0\% & -0.009 & 0.011 & 8.1 & 23.3 & 37.2 & 50.0 \\
M2 central & $\tau_H$ & 86.0\% & -0.000 & 0.003 & 43.0 & 77.9 & 88.4 & 91.9 \\
M2 central & $\tau_k$ & 86.0\% & -0.405 & 1.422 & 44.2 & 74.4 & 89.5 & 95.3 \\
M2 fast & $\alpha_H$ & 74.0\% & -1.130 & 1.436 & 20.3 & 47.3 & 58.1 & 66.2 \\
M2 fast & $\alpha_k$ & 74.0\% & 0.001 & 0.037 & 48.6 & 79.7 & 90.5 & 95.9 \\
M2 fast & $\beta_0$ & 74.0\% & 0.017 & 0.054 & 48.6 & 73.0 & 86.5 & 93.2 \\
M2 fast & $\beta_H$ & 74.0\% & 0.000 & 2.569 & 39.2 & 73.0 & 83.8 & 89.2 \\
M2 fast & $n_{\text{eff}}$ & 74.0\% & -0.011 & 0.025 & 44.6 & 67.6 & 77.0 & 86.5 \\
M2 fast & $s_k$ & 74.0\% & -0.009 & 0.010 & 5.4 & 16.2 & 31.1 & 41.9 \\
M2 fast & $\tau_H$ & 74.0\% & 0.000 & 0.003 & 39.2 & 73.0 & 83.8 & 89.2 \\
M2 fast & $\tau_k$ & 74.0\% & 0.089 & 1.487 & 50.0 & 74.3 & 81.1 & 91.9 \\
M2 slow & $\alpha_H$ & 91.0\% & 0.012 & 0.488 & 50.5 & 73.6 & 89.0 & 93.4 \\
M2 slow & $\alpha_k$ & 91.0\% & -0.004 & 0.042 & 46.2 & 73.6 & 85.7 & 89.0 \\
M2 slow & $\beta_0$ & 91.0\% & 0.011 & 0.071 & 41.8 & 78.0 & 93.4 & 96.7 \\
M2 slow & $\beta_H$ & 91.0\% & 0.440 & 1.225 & 51.6 & 78.0 & 86.8 & 91.2 \\
M2 slow & $n_{\text{eff}}$ & 91.0\% & -0.008 & 0.035 & 44.0 & 73.6 & 85.7 & 92.3 \\
M2 slow & $s_k$ & 91.0\% & -0.009 & 0.010 & 13.2 & 25.3 & 34.1 & 50.5 \\
M2 slow & $\tau_H$ & 91.0\% & -0.002 & 0.011 & 51.6 & 78.0 & 86.8 & 91.2 \\
M2 slow & $\tau_k$ & 91.0\% & 0.047 & 1.109 & 61.5 & 89.0 & 95.6 & 96.7 \\
M2 strong & $\alpha_H$ & 75.0\% & -0.559 & 0.784 & 26.7 & 57.3 & 74.7 & 81.3 \\
M2 strong & $\alpha_k$ & 75.0\% & -0.006 & 0.055 & 50.7 & 78.7 & 90.7 & 97.3 \\
M2 strong & $\beta_0$ & 75.0\% & 0.028 & 0.084 & 44.0 & 66.7 & 89.3 & 92.0 \\
M2 strong & $\beta_H$ & 75.0\% & 0.084 & 0.789 & 58.7 & 85.3 & 92.0 & 96.0 \\
M2 strong & $n_{\text{eff}}$ & 75.0\% & -0.004 & 0.015 & 41.3 & 72.0 & 88.0 & 93.3 \\
M2 strong & $s_k$ & 75.0\% & -0.008 & 0.010 & 14.7 & 45.3 & 60.0 & 68.0 \\
M2 strong & $\tau_H$ & 75.0\% & -0.000 & 0.002 & 58.7 & 85.3 & 92.0 & 96.0 \\
M2 strong & $\tau_k$ & 75.0\% & -0.517 & 1.878 & 53.3 & 80.0 & 93.3 & 94.7 \\
M2 weak & $\alpha_H$ & 86.0\% & -0.083 & 0.760 & 47.7 & 77.9 & 83.7 & 93.0 \\
M2 weak & $\alpha_k$ & 86.0\% & -0.000 & 0.029 & 55.8 & 81.4 & 89.5 & 97.7 \\
M2 weak & $\beta_0$ & 86.0\% & 0.002 & 0.056 & 44.2 & 74.4 & 86.0 & 91.9 \\
M2 weak & $\beta_H$ & 86.0\% & 1.151 & 4.355 & 46.5 & 74.4 & 89.5 & 95.3 \\
M2 weak & $n_{\text{eff}}$ & 86.0\% & -0.001 & 0.032 & 50.0 & 76.7 & 89.5 & 93.0 \\
M2 weak & $s_k$ & 86.0\% & -0.008 & 0.009 & 3.5 & 22.1 & 40.7 & 55.8 \\
M2 weak & $\tau_H$ & 86.0\% & 0.001 & 0.010 & 46.5 & 74.4 & 89.5 & 95.3 \\
M2 weak & $\tau_k$ & 86.0\% & -0.136 & 1.074 & 50.0 & 82.6 & 90.7 & 91.9 \\
\bottomrule
\end{tabular}
\label{tab:parameter_inference_validation}
\end{table}

\FloatBarrier

\subsection{Predictive model comparison and parameter estimates}
\label{model_comparison_section}

This section provides the complete results of the predictive model comparison and Bayesian parameter inference. Table~\ref{priors_summary} summarizes the prior distributions, while Table~\ref{tab:MC_datasets_res_c} reports the main model comparison results alongside additional fitting configurations explored to improve convergence. Detailed posterior parameter estimates and MCMC diagnostics for the DANA, Bonaire, and Mazón datasets are provided in Tables~\ref{tab:inference_dana}, \ref{tab:inference_bonaire}, and \ref{tab:inference_mazondimision}, respectively.

\begin{table}[h!]
\centering
\caption{Prior distributions used in the Bayesian models. For log-normal distributions, $\mu$ and $\sigma$ refer to location and standard deviation on the logarithmic scale. Shock-onset priors apply to DANA and Bonaire, documented demonstration times were fixed for the Mazón protest narrative.}
\label{priors_summary}
\begin{tabular}{lcccc}
\hline
\textbf{Parameter} & \textbf{Symbol} & \textbf{Prior} & \textbf{Values} & \textbf{Units}\\
\hline
Baseline log-intensity & $\beta_0$ & Normal & $\mu = \text{log}(\bar y_{\text{obs}}/dt), \sigma = 1$ & dimensionless\\

Weekly Fourier coefficients & $\beta_{\text{weekly}}$ & Normal& $\mu = 0, \sigma=0.5$ & dimensionless\\

Daily Fourier coefficients & $\beta_{\text{daily}}$ & Normal & $\mu = 0, \sigma = 0.5$ & dimensionless \\
Shock onset & $s_k$ & Normal & $\mu=s_k^{\mathrm{known}}, \sigma = 0.2$ & days \\

Shock amplitude & $\alpha_k$ & Half-normal & $\sigma = 2$ & dimensionless\\

Shock decay timescale & $\tau_k$ & Log-normal &  $\mu = \log(3), \sigma = 0.5$ & days\\

Effective branching ratio & $n_{\text{eff}}$ & Log-normal & $\mu = \text{log}(0.6), \sigma = 0.6$ & dimensionless\\

Hawkes decay rate & $\beta_H$ & Log-normal & $\mu = \log (2), \sigma = 0.5$ & days$^{-1}$\\
\hline
\end{tabular}
\end{table}

\begin{table}[h!]
\centering
\small
\caption{Predictive model comparison and posterior estimates under different fitting configurations. The main analyses used four MCMC chains, with 1,500 tuning iterations and 1,200 posterior draws per chain. The configurations reported in the main text are highlighted in bold. Additional configurations were explored to assess convergence and sensitivity to model settings.}
\setlength{\tabcolsep}{2.4pt}
\begin{tabular}{lcccccc}
\toprule
Narrative & $\sigma_{s_k}$ & $\Delta$ELPD$_{2,1}$ & $n_{\text{eff}}$ & $\tau_H$ (h) & {\footnotesize$\text{max}(\hat{R})$} &  {\footnotesize $\text{min}(\text{ESS})$}\\
\midrule
\textbf{DANA (2025/03/01)} & 0.2 & 7600.0 $\pm$ 280.0 & 0.820 $\pm$ 0.007 [0.81, 0.83] & 0.52 $\pm$ 0.01 [0.50, 0.53] & 1.0 & 1334 \\
DANA (2025/03/01) & 1 & 7700.0 $\pm$ 280.0 & 0.820 $\pm$ 0.007 [0.81, 0.83] & 0.52 $\pm$ 0.01 [0.50, 0.53] & 1.05 & 74 \\
DANA (2024/12/20) & 0.2 & 7600.0 $\pm$ 290.0 & 0.905 $\pm$ 0.008 [0.89, 0.92] & 0.39 $\pm$ 0.01 [0.38, 0.41] & 1.01 & 967 \\
\textbf{Bonaire (2025/03/01)} & 0.2 & 400.0 $\pm$ 34.0 & 0.66 $\pm$ 0.02 [0.62, 0.7] & 1.22 $\pm$ 0.09 [1.09, 1.41] & 1.0 & 4817 \\
Bonaire (2025/03/30) & 1 & 300.0 $\pm$ 34.0 & 0.61 $\pm$ 0.02 [0.57, 0.64] & 1.22 $\pm$ 0.08 [1.09, 1.33] & 1.02 & 496 \\
Bonaire (2024/12/20) & 0.2 & 300.0 $\pm$ 32.0 & 0.77 $\pm$ 0.03 [0.73, 0.82] & 1.07 $\pm$ 0.08 [0.96, 1.20] & 1.0 & 2749 \\
Bonaire 2 (2025/03/30) & 1 & 300.0 $\pm$ 23.0 & 0.43 $\pm$ 0.03 [0.38, 0.48] & 1.1 $\pm$ 0.1 [0.96, 1.33] & 1.82 & 5 \\
Bonaire 2 (2024/12/20) & 0.2 & 200.0 $\pm$ 22.0 & 0.60 $\pm$ 0.04 [0.54, 0.66] & 1.0 $\pm$ 0.1 [0.83, 1.20] & 1.01 & 275 \\
Bonaire 2 (2025/03/01) & 0.2 & 200.0 $\pm$ 25.0 & 0.47 $\pm$ 0.03 [0.42, 0.52] & 1.2 $\pm$ 0.1 [0.96, 1.41] & 1.42 & 8 \\
\textbf{Mazón (4 chains)} & fixed  & 3100.0 $\pm$ 110.0 & 0.69 $\pm$ 0.01 [0.68, 0.71] & 1.17 $\pm$ 0.04 [1.09, 1.20] & 1.0 & 2265\\
Mazón (2 chains) & 1 & 2800.0 $\pm$ 110.0 & 0.67 $\pm$ 0.01 [0.65, 0.69] & 1.17 $\pm$ 0.04 [1.09, 1.26] & 1.86 & 2 \\
Mazón (3 chains) & 1 & 2800.0 $\pm$ 110.0 & 0.66 $\pm$ 0.01 [0.64, 0.68] & 1.17 $\pm$ 0.04 [1.09, 1.26] & 1.67 & 4 \\
Mazón (4 chains) & 0.2 & 2900.0 $\pm$ 110.0 & 0.68 $\pm$ 0.01 [0.66, 0.7] & 1.18 $\pm$ 0.04 [1.14, 1.26] & 1.38 & 9 \\
\bottomrule
\end{tabular}
\label{tab:MC_datasets_res_c}
\end{table}


\begin{table}[h!]
\centering
\caption{Posterior parameter estimates and MCMC diagnostics for the DANA. Mean and SD denote the posterior mean and standard deviation; ETI89$\%$ LB and UB indicate the lower and upper bounds of the 89$\%$ equal-tailed credible interval; ESS Bulk and ESS Tail represent the bulk and tail effective sample sizes; $\hat{R}$ is the rank-normalized convergence diagnostic; and MCSE Mean and MCSE SD denote the Monte Carlo standard errors of the posterior mean and standard deviation, respectively.}
\resizebox{\textwidth}{!}{%
\begin{tabular}{lrrrrrrrrr}
\hline
Param & Mean & SD & ETI$_{89\%}$ LB & ETI$_{89\%}$ UB & ESS Bulk & ESS Tail & $\hat{R}$ & MCSE Mean & MCSE SD \\
\hline
$\beta_0$ & 3.358 & 0.051 & 3.3 & 3.4 & 4195 & 3066 & 1.00 & 0.00079 & 0.00054 \\
$\alpha_{\mathrm{k},0}$ & 3.799 & 0.054 & 3.7 & 3.9 & 4629 & 3888 & 1.00 & 0.0008 & 0.00055 \\
$\tau_{\mathrm{k},0}$ & 34.91 & 1.18 & 33.0 & 37.0 & 4347 & 3778 & 1.00 & 0.018 & 0.013 \\
$s_{\mathrm{k},0}$ & 10.1 & 0.012 & 10.0 & 10.0 & 1334 & 968 & 1.00 & 0.00071 & 0.0011 \\
$n_{\mathrm{eff}}$ & 0.8195 & 0.0072 & 0.81 & 0.83 & 4911 & 3890 & 1.00 & 0.0001 & 0.000074 \\
$\beta_H$ & 46.13 & 0.98 & 45.0 & 48.0 & 7146 & 4097 & 1.00 & 0.012 & 0.0080 \\
$\alpha_H$ & 34.93 & 0.79 & 34.0 & 36.0 & 6394 & 4173 & 1.00 & 0.0098 & 0.0068 \\
\hline
\end{tabular}}
\label{tab:inference_dana}
\end{table}

\begin{table}[h!]
\centering
\caption{Posterior summaries and MCMC diagnostics for Bonaire.}
\resizebox{\textwidth}{!}{%
\begin{tabular}{lrrrrrrrrr}
\hline
Param & Mean & SD & ETI$_{89\%}$ LB & ETI$_{89\%}$ UB & ESS Bulk & ESS Tail & $\hat{R}$ & MCSE Mean & MCSE SD \\
\hline
$\beta_0$ & 1.197 & 0.077 & 1.1 & 1.3 & 5580 & 3951 & 1.00 & 0.0010 & 0.00075 \\
$\alpha_{\mathrm{k},0}$ & 2.494 & 0.158 & 2.2 & 2.7 & 5251 & 3906 & 1.00 & 0.0022 & 0.0016 \\
$\tau_{\mathrm{k},0}$ & 19.9 & 2.44 & 16.0 & 24.0 & 6338 & 3936 & 1.00 & 0.031 & 0.022 \\
$s_{\mathrm{k},0}$ & 8.9583 & 0.026 & 8.9 & 9.0 & 4817 & 2043 & 1.00 & 0.00048 & 0.00061 \\
$n_{\mathrm{eff}}$ & 0.6628 & 0.0247 & 0.62 & 0.7 & 6070 & 3830 & 1.00 & 0.00032 & 0.00022 \\
$\beta_H$ & 19.61 & 1.46 & 17.0 & 22.0 & 7575 & 3697 & 1.00 & 0.017 & 0.013 \\
$\alpha_H$ & 12.55 & 0.93 & 11.0 & 14.0 & 10339 & 3978 & 1.00 & 0.0091 & 0.0068 \\
\hline
\end{tabular}}
\label{tab:inference_bonaire}
\end{table}

\begin{table}[h!]
\centering
\caption{Posterior summaries and MCMC diagnostics for Mazón case.}
\resizebox{\textwidth}{!}{%
\begin{tabular}{lrrrrrrrrr}
\hline
Param & Mean & SD & ETI$_{89\%}$ LB & ETI$_{89\%}$ UB & ESS Bulk & ESS Tail & $\hat{R}$ & MCSE Mean & MCSE SD \\
\hline
$\beta_0$ & 1.821 & 0.0432 & 1.8 & 1.9 & 4608 & 3889 & 1.00 & 0.00063 & 0.00046 \\
$\alpha_{\mathrm{k},0}$ & 2.64 & 0.129 & 2.4 & 2.8 & 5626 & 3551 & 1.00 & 0.0017 & 0.0012 \\
$\alpha_{\mathrm{k},1}$ & 1.29 & 0.52 & 0.46 & 2.1 & 2457 & 1913 & 1.00 & 0.01 & 0.0067 \\
$\alpha_{\mathrm{k},2}$ & 1.94 & 0.61 & 0.85 & 2.8 & 2546 & 1641 & 1.00 & 0.013 & 0.0086 \\
$\alpha_{\mathrm{k},3}$ & 0.62 & 0.39 & 0.095 & 1.3 & 2666 & 1915 & 1.00 & 0.0065 & 0.0050 \\
$\alpha_{\mathrm{k},4}$ & 1.007 & 0.131 & 0.81 & 1.2 & 6113 & 3406 & 1.00 & 0.0018 & 0.0018 \\
$\alpha_{\mathrm{k},5}$ & 0.67 & 0.43 & 0.09 & 1.4 & 2680 & 2223 & 1.00 & 0.0075 & 0.0059 \\
$\alpha_{\mathrm{k},6}$ & 0.91 & 0.4 & 0.32 & 1.6 & 3089 & 2323 & 1.00 & 0.0068 & 0.0054 \\
$\alpha_{\mathrm{k},7}$ & 0.312 & 0.239 & 0.028 & 0.76 & 3714 & 2455 & 1.00 & 0.0032 & 0.0030 \\
$\alpha_{\mathrm{k},8}$ & 0.54 & 0.356 & 0.064 & 1.2 & 3002 & 2271 & 1.00 & 0.0058 & 0.0043 \\
$\alpha_{\mathrm{k},9}$ & 0.314 & 0.262 & 0.024 & 0.8 & 3179 & 2256 & 1.00 & 0.0037 & 0.0040 \\
$\alpha_{\mathrm{k},10}$ & 0.94 & 0.52 & 0.16 & 1.8 & 2265 & 1767 & 1.00 & 0.01 & 0.0063 \\
$\alpha_{\mathrm{k},11}$ & 2.245 & 0.172 & 2.0 & 2.5 & 6092 & 3906 & 1.00 & 0.0022 & 0.0016 \\
$\tau_{\mathrm{k},0}$ & 15.6 & 2.03 & 13.0 & 19.0 & 4416 & 3838 & 1.00 & 0.031 & 0.023 \\
$\tau_{\mathrm{k},1}$ & 2.2 & 1.25 & 0.94 & 4.3 & 6017 & 3343 & 1.00 & 0.019 & 0.036 \\
$\tau_{\mathrm{k},2}$ & 1.5 & 0.8 & 0.79 & 2.7 & 3605 & 2048 & 1.00 & 0.016 & 0.062 \\
$\tau_{\mathrm{k},3}$ & 2.97 & 1.64 & 1.2 & 6.0 & 10309 & 3832 & 1.00 & 0.021 & 0.029 \\
$\tau_{\mathrm{k},4}$ & 27.2 & 7.7 & 15.0 & 40.0 & 3965 & 2711 & 1.00 & 0.12 & 0.091 \\
$\tau_{\mathrm{k},5}$ & 2.51 & 1.36 & 1.0 & 4.9 & 7686 & 3630 & 1.00 & 0.018 & 0.03 \\
$\tau_{\mathrm{k},6}$ & 3.23 & 1.59 & 1.3 & 6.1 & 8328 & 3558 & 1.00 & 0.019 & 0.024 \\
$\tau_{\mathrm{k},7}$ & 3.15 & 1.66 & 1.2 & 6.3 & 10260 & 3719 & 1.00 & 0.02 & 0.022 \\
$\tau_{\mathrm{k},8}$ & 2.48 & 1.1 & 1.1 & 4.5 & 7777 & 3986 & 1.00 & 0.014 & 0.017 \\
$\tau_{\mathrm{k},9}$ & 2.58 & 1.31 & 1.1 & 4.9 & 6900 & 3450 & 1.00 & 0.017 & 0.026 \\
$\tau_{\mathrm{k},10}$ & 2.3 & 1.14 & 1.1 & 4.5 & 6349 & 3439 & 1.00 & 0.018 & 0.025 \\
$\tau_{\mathrm{k},11}$ & 9.01 & 1.51 & 6.8 & 12.0 & 7462 & 3566 & 1.00 & 0.017 & 0.014 \\
$n_{\mathrm{eff}}$ & 0.6941 & 0.0116 & 0.68 & 0.71 & 6218 & 3976 & 1.00 & 0.00015 & 0.00011 \\
$\beta_H$ & 20.55 & 0.66 & 20.0 & 22.0 & 8413 & 3806 & 1.00 & 0.0072 & 0.0051 \\
$\alpha_H$ & 13.765 & 0.436 & 13.0 & 14.0 & 9138 & 3676 & 1.00 & 0.0045 & 0.0033 \\
\hline
\end{tabular}}
\label{tab:inference_mazondimision}
\end{table}

\FloatBarrier

\section{Additional model assessments}

\subsection{Sensitivity to temporal aggregation}
\label{sec_sensitivity}

\begin{figure}[h!]
    \centering
    \includegraphics[width=\linewidth]{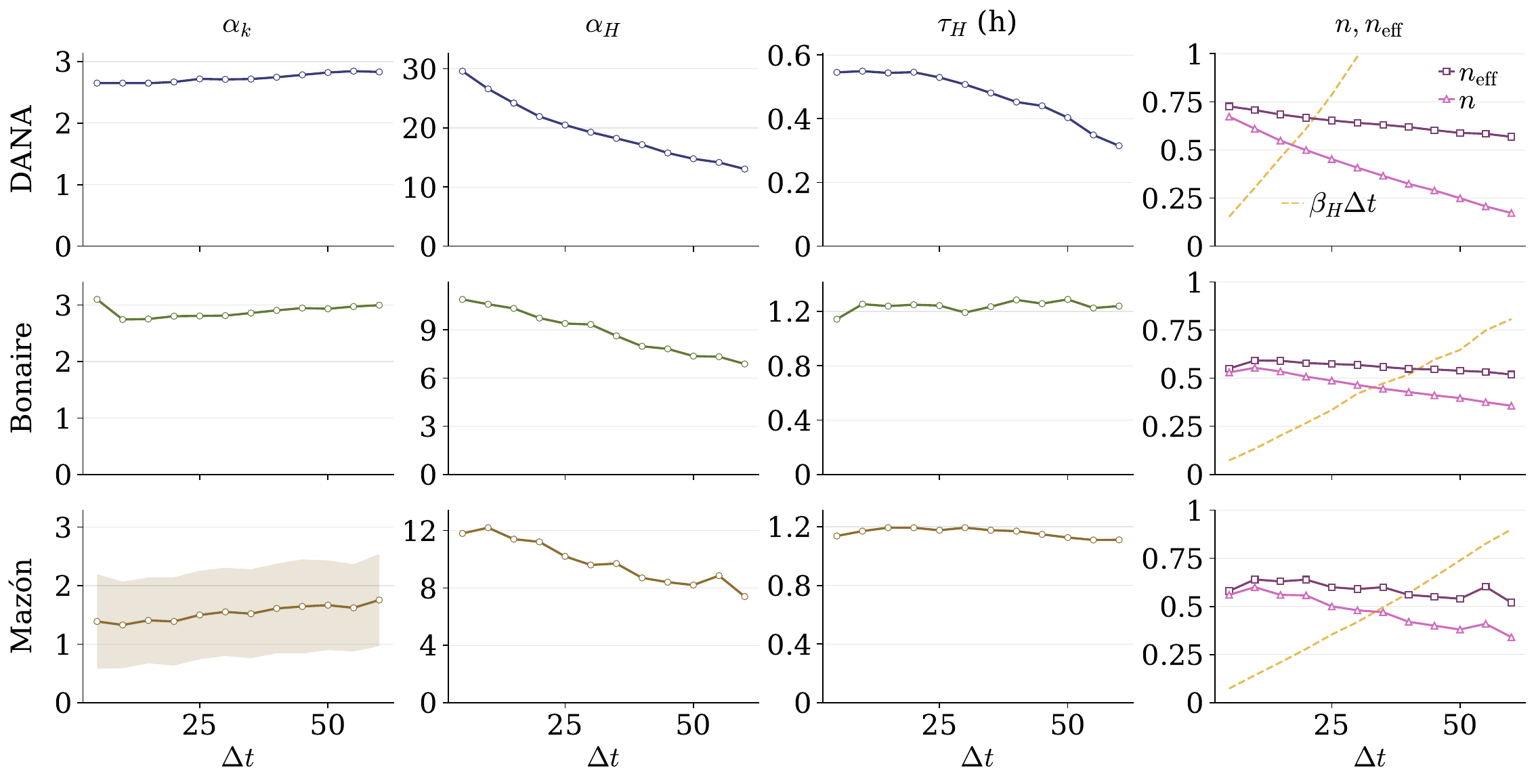}
    \caption{Sensitivity of parameter estimates to temporal aggregation for (a) DANA, (b) Bonaire, and (c) Mazón, across bin widths ranging from 5 to 60 minutes. For Mazón protests, the shock amplitude $\alpha_k$ is summarized by the mean across the 12 modeled shocks, with shading indicating one standard deviation across their posterior means. The final column compares the effective discrete branching ratio $n_{\mathrm{eff}}$, the corresponding continuous-time branching ratio $n$, and the dimensionless quantity $\beta_H\Delta t$. The DANA results were obtained using a preliminary model specification that included an additional trend component and are therefore not directly comparable to the parameter estimates reported in the main text.}
    \label{fig:mc_timescales}
\end{figure}

To assess the sensitivity of parameter estimates to temporal aggregation, we conducted a preliminary analysis using bin widths ranging from 5 to 60 minutes, in increments of 5 minutes (Fig.~\ref{fig:mc_timescales}). The estimated Hawkes timescale $\tau_H$ and exogenous shock amplitude $\alpha_k$ remained relatively stable across resolutions, whereas the effective branching ratio $n_{\mathrm{eff}}$ and excitation amplitude $\alpha_H$ generally decreased with increasing bin width. The discrepancy between $n_{\mathrm{eff}}$ and the continuous-time branching ratio $n=\alpha_H/\beta_H$ increased with temporal aggregation, highlighting the importance of accounting for the discrete-time formulation when interpreting self-excitation strength.

These findings show the sensitivity of self-excitation estimates to temporal aggregation and provide additional motivation for using five-minute bins in the main analysis. This preliminary analysis used an earlier model specification that included an additional trend component for the DANA dataset. Consequently, the corresponding parameter estimates are not directly comparable to those reported in the main analysis.

\FloatBarrier
\subsection{Continuous-time posterior predictive assessment of multiscale dispersion}
\label{sec:fano_posterior}

\begin{figure}[h!]
    \centering
    (a) DANA \hspace{3.5cm}(b) Bonaire  \hspace{3.5cm}(c) Mazón\\
    \includegraphics[width=0.9\linewidth]{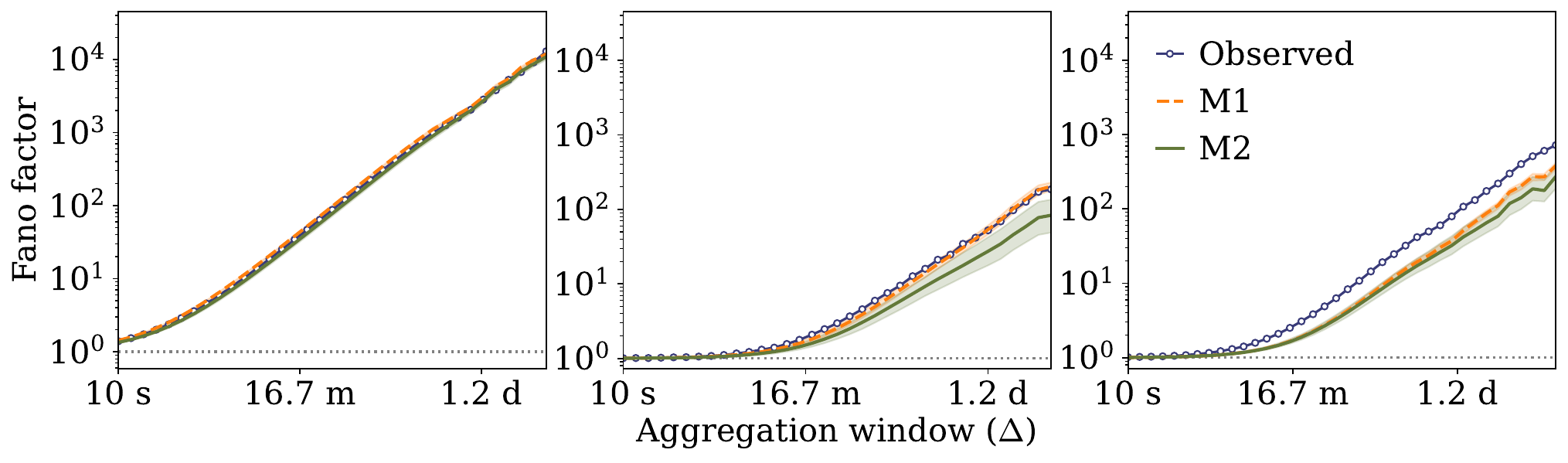}
    
    \caption{Multiscale Fano factor of observed TikTok publication activity and continuous-time posterior predictive simulations from M1 and M2 for (a) general DANA, (b) Bonaire, and (c) Mazón. Simulations were generated from posterior samples of models fitted at five-minute resolution. Lines indicate the observed Fano factor and the predictive medians of M1 and M2, while shaded regions represent central 95\% posterior predictive intervals. The horizontal dotted line indicates the homogeneous Poisson reference ($F=1$).}
    \label{fig:fano_posterior}
\end{figure}

To assess whether the inferred models reproduce the multiscale dispersion observed in the empirical data, we performed a continuous-time posterior predictive sensitivity analysis using posterior samples obtained from the discrete-time models fitted at five-minute resolution (Fig. \ref{fig:fano_posterior}).

We generated continuous-time event sequences by sampling parameter values from the posterior distributions of M1 and M2. To map the discrete-time posterior parameters to the continuous-time process, we used  $n_{\mathrm{cont}}=n_{\mathrm{eff}}$ and $\alpha_H^{\mathrm{cont}}=n_{\mathrm{eff}}\beta_H$. The simulated event sequences were aggregated using the same bin widths as the empirical data. We report the posterior predictive median and central 95\% intervals at each scale.

The empirical Fano factor increased with aggregation scale, indicating substantial multiscale overdispersion. Both models reproduced this qualitative increase but generally underestimated its magnitude. Across all three datasets, M1 more closely approximated the empirical Fano factor than M2, although neither model fully reproduced the observed multiscale dispersion. These findings suggest that additional temporal heterogeneity may be required to account for the magnitude of the observed dispersion.

\FloatBarrier

\section{Content analysis}

\subsection{Visual and audio content recurrence}

\begin{figure}[h!]
    \centering
    \includegraphics[width=0.9\linewidth]{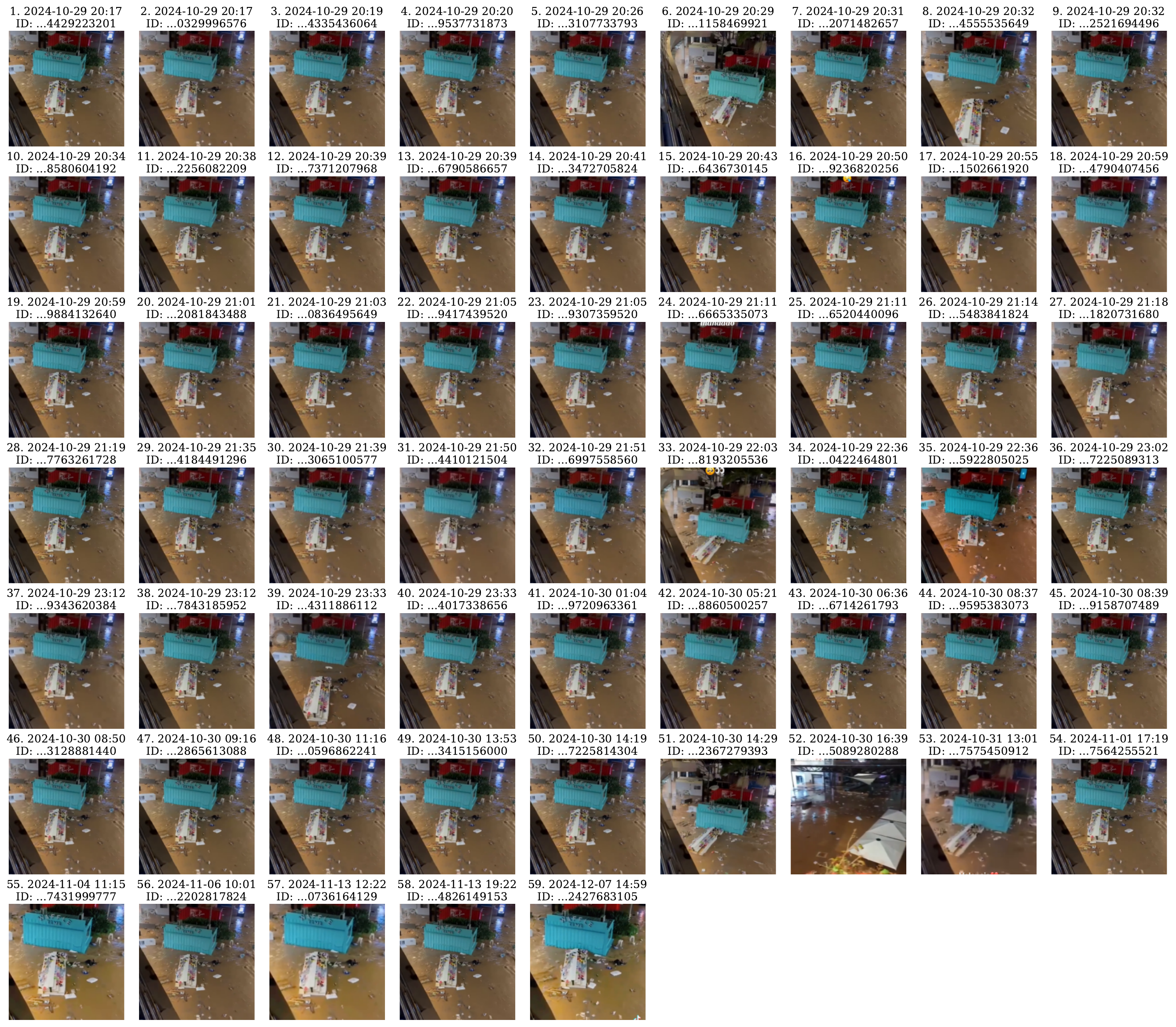}
    \caption{Frames from the 59 videos belonging to the largest connected component of the similarity graph for the Bonaire narrative, arranged in chronological order. Each frame was extracted at 20$\%$ of the corresponding video's duration.}
    \label{fig:largest_component}
\end{figure}

\begin{figure}
    \centering
    \includegraphics[width=0.49\linewidth]{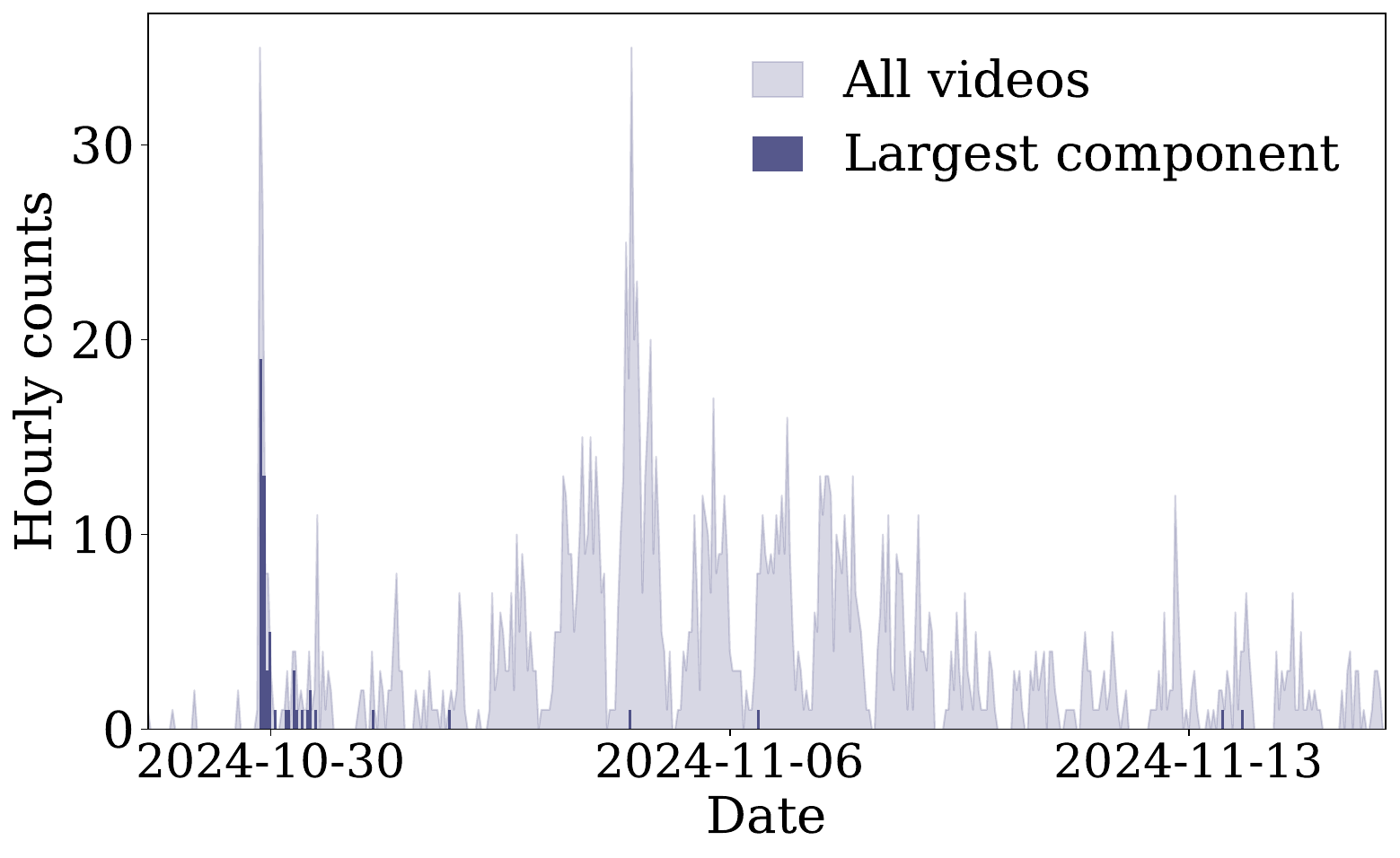}
    \includegraphics[width=0.49\linewidth]{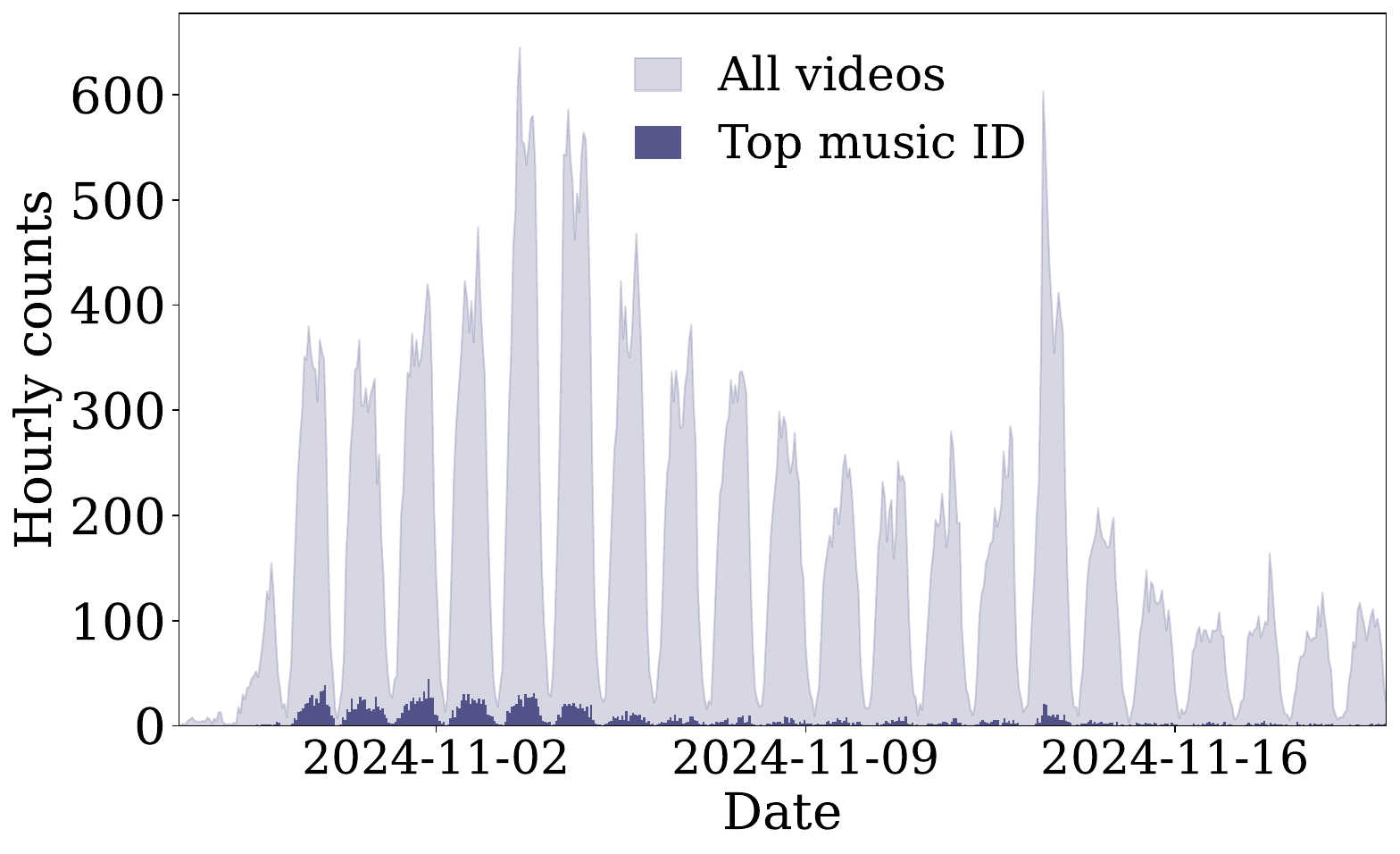}
    \caption{(a) Hourly counts of Bonaire videos, with highlighting videos belonging to the largest connected component of the similarity graph. (b) Hourly counts of published DANA videos, with bars highlighting videos using the most frequently occurring music ID.}
    \label{fig:timeseries_Rep}
\end{figure}

This section provides examples of the content reuse patterns identified in our analysis. Fig.~\ref{fig:largest_component} shows video frames extracted at 20\% of each video's duration from the largest connected component of the Bonaire visual similarity network, arranged chronologically. The frames depict flooding in the Bonaire parking area and show nearly identical scenes, including a distinctive blue container surrounded by water. This content appeared early in the observation period, as illustrated in Fig.~\ref{fig:timeseries_Rep}(a), where the corresponding video counts are highlighted.

Content reuse was also observed through the analysis of music IDs. In the DANA dataset, the most frequently reused music ID appeared in 3,247 videos, out of a total of 71,752 distinct music IDs identified in the dataset, shown in Fig.~\ref{fig:timeseries_Rep} (b). This most reused ID corresponds to a piano piece titled ``Tristeza y Pena". 

\FloatBarrier

\subsection{Topic analysis}
\label{section_topic_analysis}

We applied a topic modeling pipeline based on BERTopic~\cite{grootendorst2022bertopic} to analyze the text associated with TikTok videos. 

Video descriptions were preprocessed by removing punctuation, digits, URLs, repeated characters, and common platform engagement terms (e.g., viral, tiktok, meme), followed by Spanish stop-word filtering. Duplicate descriptions were identified, and only one instance of each unique text was retained for model training to avoid overrepresenting repeated content.

Semantic embeddings were computed using the multilingual Sentence-Transformer model paraphrase-multilingual-MiniLM-L12-v2. These embeddings were reduced in dimensionality with UMAP and clustered using HDBSCAN to infer topic groups without predefining their number. Topic keywords were extracted with a CountVectorizer. BERTopic was configured to compute probabilistic topic assignments with a minimum topic size of 50. 

Finally, topic assignments were mapped back to all videos, including those with duplicate descriptions. We also explored incorporating available speech-to-text transcriptions to enrich the textual information, but this did not improve the resulting topic representations.

The following tables report the topics identified in each dataset, together with their assigned video counts and qualitative descriptions. Topic labels and summaries were derived from the associated textual content and are intended to facilitate interpretation rather than represent predefined categories.

\subsubsection*{Topics in the DANA dataset}
{
\footnotesize
\setlength{\tabcolsep}{2pt}
\renewcommand{\arraystretch}{1.15}

\begin{longtable}{
    >{\centering\arraybackslash}p{0.5cm}
    >{\centering\arraybackslash}p{1.1cm}
    >{\raggedright\hyphenpenalty=10000\exhyphenpenalty=10000\arraybackslash}p{4.7cm}
    >{\raggedright\arraybackslash}p{9.5cm}
}

\toprule
\textbf{i} &
\textbf{Count} &
\textbf{Name} &
\textbf{Topic Summary} \\
\midrule
0 & 22927 & DANA floods: disaster response and solidarity & General coverage of the DANA floods in Valencia, including damage, rescue operations, community solidarity, charitable initiatives, political responses, and updates on the evolving situation. \\

1 & 5716 & Extreme weather and flood impacts & Footage and reports of extreme rainfall, flooding, and damage in affected areas, including casualties, infrastructure disruption, and discussions of climate change. \\

2 & 2819 & Political accountability and public protests & Criticism of government responses to the disaster, including accusations of mismanagement, public demonstrations, and calls for political resignations. \\

3 & 2498 & 	Community volunteering and mutual aid & Grassroots volunteer initiatives, including the distribution of supplies, coordination of assistance, youth participation, and expressions of gratitude toward volunteers. \\

4 & 2394 & News reporting and media coverage & 	News reports, journalistic commentary, and explanatory videos about the floods, including discussions of media coverage, sensationalism, and misinformation. \\

5 & 2245 & Royal family visits and public reactions & Coverage of royal family visits and commemorative events, including contrasting public reactions and debates about institutional responses to the disaster. \\

6 & 1086 & Food donations and business solidarity & Initiatives by individuals and businesses to provide food, essential supplies, and other forms of assistance to affected communities. \\

7 & 933 & Animal rescue and shelter support & Rescue of animals affected by the floods, damage to shelters, veterinary assistance, and fundraising initiatives for animal care. \\

8 & 890 & Vehicle damage and compensation claims & Destruction of vehicles, insurance and compensation procedures, mobility difficulties, and repair services following the floods. \\

9 & 855 & Football events and sporting solidarity & Football match disruptions, tributes to flood victims, charitable initiatives by clubs, and debates about the continuation of sporting events. \\

10 & 751 & Fundraising and aid distribution & Donation campaigns and distribution of assistance, including concerns about transparency, reliability, and the verification of charitable initiatives. \\

11 & 668 & Rescue operations and missing persons & Rescue footage, searches for missing individuals, survivor accounts, reunifications, and tributes to victims and emergency responders. \\

12 & 601 & Psychological support and emotional recovery & Discussions of psychological distress following the disaster, mental health resources, coping strategies, and experiences of affected individuals. \\

13 & 490 & Immigration rights and legal assistance & Information about residency procedures, lost documentation, legal assistance, and access to social protection for migrants affected by the floods. \\

14 & 441 & Bonaire shopping center and supply disruptions & Coverage of flooding at the Bonaire shopping center, including parking-area rumors, supply shortages, commercial disruptions, and recovery efforts. \\

15 & 392 & Christmas toy donations for affected children & Toy donation campaigns and charitable initiatives aimed at supporting children and families affected by the floods during the Christmas period. \\

16 & 372 & Government assistance and funding disputes & Debates about public financial assistance, delays in aid distribution, government responsibilities, and allegations of mismanagement. \\

17 & 362 & 	Firefighter response and emergency coordination & Firefighter rescue operations, public recognition of emergency personnel, coordination difficulties, and discussions of international assistance. \\

18 & 318 & 	Police response and public criticism & Police involvement in rescue and security operations, including expressions of appreciation and criticism of institutional responses. \\

19 & 311 & International and migrant community solidarity & Expressions of support from international and migrant communities, including multilingual messages, diaspora fundraising, and international perspectives on the disaster. \\

20 & 244 & Flood protection and infrastructure recovery & Reconstruction activities, building repairs, flood-protection measures, and the reopening of affected businesses. \\

21 & 216 & Transport disruptions and service restoration & Disruption and gradual restoration of public transport and mobility services, including metro and airport operations. \\

22 & 212 & Aerial footage and disaster monitoring & Drone footage, satellite imagery, and other visual representations of the disaster, including monitoring activities and discussions of potentially misleading images. \\

23 & 200 & 	Commemorations and return to everyday activities & References to holidays, local celebrations, commemorative activities, and the gradual resumption of everyday life after the disaster. \\

24 & 190 & Employment rights and business recovery & Workplace safety, employment protections, temporary employment measures, union demands, and the recovery of affected businesses. \\

25 & 169 & School closures and educational recovery & Damage to educational facilities, school closures and reopening, family concerns, and the use of schools for emergency assistance. \\

26 & 168 & Cultural institutions and book donations & Damage to libraries and bookstores, book donation campaigns, publishing-sector solidarity, and initiatives supporting cultural recovery. \\

27 & 142 & Clothing donations and charitable initiatives & Clothing collection and distribution, concerns about excess donations, and fundraising through merchandise and other charitable activities. \\

28 & 140 & Healthcare services and medical assistance & Damage to pharmacies and healthcare facilities, emergency medical needs, and volunteer support for affected health services. \\

29 & 125 & Holiday commemorations and tributes to victims & Christmas decorations, public memorials, candles, flowers, and other symbolic tributes honoring victims during the holiday period. \\

30 & 123 & Emergency alerts and disaster preparedness & Criticism of emergency warning delays, information about mobile alerts and siren systems, and discussions of emergency preparedness. \\

31 & 105 & Insurance procedures and legal guidance & Insurance claims, compensation procedures, administrative difficulties, and legal advice for individuals affected by the floods. \\

32 & 78 & 	Bonaire parking rumors and official verification & Claims about alleged fatalities in the Bonaire parking area, alongside police inspections, official statements, and efforts to verify circulating information. \\

\addlinespace
\midrule

33 & 37 & Youth volunteering and generational identity & Youth participation in volunteer activities, including narratives challenging negative generational stereotypes and emphasizing solidarity and Valencian identity. \\

34 & 26 & 	3D printing and volunteer equipment & Community initiatives using 3D printing to produce tools and protective equipment for volunteers and recovery activities. \\

35 & 25 & Chinese community donations and solidarity & Donations and volunteer initiatives involving Chinese businesses and community members, including assistance to affected areas and accounts of community losses. \\

36 & 19 & Wellbeing activities and charitable events & Charity events involving yoga, Pilates, dance, and other wellbeing activities to raise funds and provide support to affected communities. \\

37 & 19 & Autism support and disaster accessibility & Experiences of autistic individuals and families during the disaster, including accessibility concerns, support resources, and community advocacy. \\
\bottomrule

\caption{Topics identified in the DANA dataset. The analysis included 99,964 TikTok video descriptions, of which approximately 50$\%$ were classified as outliers. Topic counts represent the number of video descriptions assigned to each topic.}
\label{table_topic_dana}
\end{longtable}
}

\subsubsection*{Topics in the Bonaire dataset}

{
\footnotesize
\setlength{\tabcolsep}{2pt}
\renewcommand{\arraystretch}{1.15}

\begin{longtable}{
    >{\centering\arraybackslash}p{0.5cm}
    >{\centering\arraybackslash}p{1.1cm}
    >{\raggedright\hyphenpenalty=10000\exhyphenpenalty=10000\arraybackslash}p{4.7cm}
    >{\raggedright\arraybackslash}p{9.5cm}
}

\toprule
\textbf{i} &
\textbf{Count} &
\textbf{Name} &
\textbf{Topic Summary} \\
\midrule

0 & 738 & Hashtag hijacking and unrelated viral content &
Lifestyle, fashion, shopping, and entertainment videos using \#DANA, \#Bonaire, and \#Valencia hashtags to gain visibility, despite having no direct connection to the disaster. \\

1 & 327 & Disaster response, political criticism and misinformation & 
Political criticism, conspiracy theories, and accusations regarding disaster management. Includes misinformation about victims, citizen activism, and expressions of grief and outrage. \\

2 & 227 & Bonaire parking rumors and public alarm &
Widespread rumors about fatalities in the flooded parking area, fueling public fear and distrust of authorities. Users engage in online investigations amid uncertainty and rapidly spreading misinformation. \\

3 & 98 & Official information and rumor verification &
Institutional and media responses addressing false claims about fatalities through official reports, fact-checking, and information from police and emergency services. \\

4 & 53 & Police inspections and visual evidence &
Institutional footage of drone surveys and technical inspections of the parking area, used to counter rumors and support official accounts. \\

5 & 46 & Iker Jiménez and media controversy &
Polarized debate over journalism and misinformation, with supporters of the program \textit{Horizonte} opposing critics who accuse it of sensationalism. \\

6 & 36 & Flooding at the Bonaire shopping center &
Footage of the flooded shopping center, concerns about evacuation and emergency management, early rumors about victims, and calls for rescue and solidarity. \\

7 & 20 & Firefighter inspections and misinformation &
Firefighters inspecting the parking area and reporting no victims, while public suspicion and rumors about mass fatalities persist. \\

8 & 16 & Viral audio recordings and unverified claims &
Circulation of alarming audio recordings and unverified testimonies about alleged fatalities, combining sensationalism with distrust of official information. \\

\bottomrule
\caption{Topics identified in the Bonaire dataset. The analysis included 1,914 TikTok video descriptions, of which approximately 18\% were classified as outliers. The maximum number of topics was set to 10.}

\label{table_bonaire}
\end{longtable}
}

\subsubsection*{Topics in the Mazón protests dataset}

{
\footnotesize
\setlength{\tabcolsep}{2pt}
\renewcommand{\arraystretch}{1.15}

\begin{longtable}{
    >{\centering\arraybackslash}p{0.5cm}
    >{\centering\arraybackslash}p{1.1cm}
    >{\raggedright\hyphenpenalty=10000\exhyphenpenalty=10000\arraybackslash}p{4.7cm}
    >{\raggedright\arraybackslash}p{9.5cm}
}

\toprule
\textbf{i} &
\textbf{Count} &
\textbf{Name} &
\textbf{Topic Summary} \\
\midrule
0 & 1790 & Political accountability and resignation demands &
Post-DANA protest and accountability discourse in Valencia, dominated by calls for Carlos Mazón's resignation and criticism of the PP regional government for alleged negligence and institutional failure. \\

1 & 1132 & Victim associations and protest mobilization &
Victim groups and public demonstrations following the DANA floods, documenting protest events, commemorations, and resignation demands directed at regional leaders. \\

2 & 420 & Regional government and political debate &
Political debate surrounding the Generalitat Valenciana after the floods, including institutional developments, opinion polls, party positioning, and discussions of government accountability. \\

3 & 86 & Judicial investigations and legal responsibility &
Judicial proceedings related to DANA emergency management, including investigations, subpoenas, disputes over responsibility for alerts, and calls for criminal accountability. \\

4 & 32 & Corruption allegations and party criticism &
Content linking post-DANA resignation demands to broader accusations of corruption against the Partido Popular and anti-party narratives. \\

5 & 31 & International solidarity and related protest movements &
Posts combining DANA-related accountability claims with wider solidarity narratives, particularly pro-Palestinian and global justice protest frames. \\

6 & 21 & Victim remembrance and collective mourning &
Remembrance and mourning of DANA victims, highlighting personal testimonies, anniversaries, solidarity, and demands for justice. \\

7 & 20 & Emergency services and crisis management &
Discussion of firefighters, forest brigades, and emergency services, focusing on operational capacity, labor protests, and crisis-management failures. \\

8 & 18 & Political responsibility and party leadership &
Archive clips and commentary debating political responsibility after the DANA, focusing on Carlos Mazón, the PP leadership, and Vox's role in the aftermath. \\
\hline
\caption{Topics identified in the Mazón protests dataset. The analysis included 5,783 TikTok video descriptions, of which approximately 39\% were classified as outliers. Topic counts represent the number of video descriptions assigned to each topic.}
\end{longtable}
}

